\documentclass[acmsmall,screen,nonacm]{acmart}

\usepackage{listings}
\usepackage{xcolor}
\usepackage{syntax}
\usepackage{subcaption}
\usepackage{tikz}
\usetikzlibrary{arrows.meta, positioning}
\usepackage{amsmath}
\usepackage{array}
\usepackage{colortbl}
\usepackage{wrapfig}
\usepackage{booktabs}
\usepackage{multirow}
\usepackage{tcolorbox}
\usepackage{enumitem}

\usepackage{pgfplots}
\pgfplotsset{compat=1.18}

\makeatletter
\@ifundefined{lx@framed}{\newif\iflatexml\latexmlfalse}{\newif\iflatexml\latexmltrue}
\makeatother
\iflatexml\usepackage{latexml}\fi 
\iflatexml
  \newcommand{\glamguide}{\textcolor{glamGuide}{\textbar}~}
\else
  \newcommand{\glamguide}{\makebox[\dimexpr 2\fontcharwd\font 120\relax][l]{\hspace{1pt}%
    \textcolor{glamGuide}{\vrule width 0.4pt height .75\baselineskip depth .25\baselineskip}}}
\fi
\iflatexml
  \newcommand{\glamcodesize}{\footnotesize}
\else
  \newcommand{\glamcodesize}{\fontsize{6pt}{7.5pt}\selectfont}
\fi
\iflatexml
  \renewenvironment{tcolorbox}[1][]{}{}
\fi

\definecolor{activegray}{gray}{0.82}

\definecolor{codeblue}{rgb}{0.12, 0.29, 0.69}
\definecolor{codegreen}{rgb}{0.13, 0.54, 0.13}
\definecolor{codegray}{rgb}{0.45, 0.45, 0.45}
\definecolor{backcolor}{gray}{0.97}

\lstdefinestyle{acmpython}{
    language=Python,
    backgroundcolor=\color{backcolor},
    basicstyle=\ttfamily\scriptsize,       
    keywordstyle=\bfseries\color{codeblue},
    commentstyle=\itshape\color{codegreen},
    stringstyle=\color{purple},
    numberstyle=\tiny\color{codegray},
    numbers=left,
    numbersep=6pt,
    frame=single,
    framerule=0.5pt,
    rulecolor=\color{codegray!40},
    breaklines=true,
    breakatwhitespace=true,
    showstringspaces=false,
    tabsize=2,
    morekeywords={True, False, None, self, assert}
}

\definecolor{ink}{HTML}{1F1F1E}
\definecolor{inkmuted}{HTML}{5C5C5A}
\definecolor{gridc}{HTML}{E4E3DF}
\definecolor{cGlamNoopt}{HTML}{DDCC77}
\definecolor{cGlamOpt}{HTML}{332288}
\definecolor{cGlamOptActiveSet}{HTML}{117733}
\definecolor{cGlamOptDeltaStepActiveSet}{HTML}{882255}
\definecolor{cGlamPushPull}{HTML}{332288}
\definecolor{cLagraph}{HTML}{44AA99}
\definecolor{cLagraphActiveSet}{HTML}{44AA99}
\definecolor{cLagraphDeltaStep}{HTML}{999933}
\definecolor{cLagraphVanilla}{HTML}{88CCEE}
\definecolor{cNetworkx}{HTML}{CC6677}

\AtBeginDocument{%
  }

\begin{document}

\title{GLAM: Graph Language for Algebraic Manipulation}

\author{Joel Mathew Cherian}
\email{jcherian32@gatech.edu}
\affiliation{
  \institution{Georgia Institute of Technology}
  \country{USA}
}
\author{Tarun Devi}
\email{tdevi3@gatech.edu}
\affiliation{
  \institution{Georgia Institute of Technology}
  \country{USA}
}
\author{Willow Ahrens}
\email{ahrens@gatech.edu}
\affiliation{
  \institution{Georgia Institute of Technology}
  \country{USA}
}


\begin{abstract}
Graphs are widely used across many domains, yet modern graph analytics libraries and DSLs often force a tradeoff between code complexity and performance. This tradeoff stems from the difficulty of expressing graph algorithms declaratively without sacrificing performance. We introduce GLAM, a declarative DSL for graph algorithms built around simple control-flow constructs and einsums. GLAM implements three novel graph algorithm optimizations as compiler transformations: active sets, push-pull, and $\Delta$-stepping, and shows that they can be applied across algorithms. In our evaluation, GLAM uses 5.5$\times$ fewer lines of code while achieving performance competitive with state-of-the-art graph analytics kernels.
\end{abstract}


\maketitle

\section{Introduction}

Graphs serve as a powerful class of data structures for modeling networks across diverse fields. Technological, social, biological, and information networks all use graphs for representation \cite{networks-book}. Researchers have proposed a wide array of graph algorithms to study relationships between nodes and/or edges within a graph. Shortest Path algorithms identify the fastest route to a destination in transportation networks \cite{route-planning}; PageRank ranks the importance of web pages \cite{page-rank}; maximum flow identifies bottlenecks in network links \cite{ford-fulkerson}; clustering detects protein families in computational biology \cite{protein-clustering}; and label propagation helps with fraud detection in financial networks \cite{label-prop}.

With the advent of AI, coding agents have made developing graph analytics kernels more accessible to users across domains. These kernels can be written from scratch, developed with libraries such as NetworkX \cite{networkx}, GraphBLAS \cite{davis2023algorithm}, SciPy \cite{scipy}, or written in Graph DSLs like GraphIt \cite{graphit} and Ligra \cite{ligra}. However, a wide gap exists between kernels generated this way and those usable in practice. This gap stems from atleast one of three primary factors: (1) \textbf{code complexity}, (2) \textbf{poor performance}, and (3) \textbf{lack of generality for optimizations}. Even with modern libraries and DSLs, users often face a trade-off between simplicity and performance. Moreover, existing tools tend to hardcode optimizations for the specific algorithms they were initially designed to support. As a result, potential performance gains are lost for novel algorithms that could otherwise benefit from these optimizations.

To tackle program complexity, we can look at different ways to represent graph algorithms. The most complex choice is to use an imperative programming language. These languages completely intertwine the algorithm with implementation details needed for performance. For example, a BFS kernel for a particular storage format would have to be entirely rewritten if a graph would benefit from a different format. Scipy \cite{scipy} and the default NetworkX \cite{networkx} backend develop graph algorithms in this way. A less complex approach is a vertex-centric \cite{malewicz-pregel-2010,graph-chi,graphlab} or edge-centric \cite{x-stream,chaos} programming model. This falls at the other end of the spectrum, with DSLs following this model being fully declarative. In such DSLs, users specify algorithms from the perspective of a single vertex or edge. This leads to a very intuitive description of an algorithm. However, such a language makes it difficult to reason about and represent optimizations outside the local context of vertices and/or edges. As a result, representing performance optimizations as program transformations becomes infeasible, which leads to suboptimal performance. An alternative powerful representation is graph algorithms in the language of linear algebra ~\cite{kepner2011graph}. This leads to a concise representation of graph algorithms using vector/matrix operations as building blocks. Additionally, since these representations consider the graph as a whole, it’s easier to introduce performance optimizations through program transformations.

\begin{figure*}[t]
\centering
\definecolor{ppShade}{RGB}{255,226,190}
\definecolor{ppKW}{RGB}{0,51,153}
\definecolor{ppFN}{RGB}{153,0,102}
\definecolor{ppNum}{RGB}{0,115,60}
\definecolor{ppLN}{gray}{0.55}
\setlength{\fboxsep}{0pt}
\definecolor{glamKW}{RGB}{0,70,160}      
\definecolor{glamName}{RGB}{140,20,90}   
\definecolor{glamAcc}{RGB}{190,80,0}     
\definecolor{glamFn}{RGB}{0,120,110}     
\definecolor{glamNum}{RGB}{0,120,40}     
\definecolor{glamGuide}{gray}{0.75}      
\lstdefinelanguage{GLAM}{
sensitive=true,
alsoother={@},
morekeywords={function,while,end,return,if,else,for},
morekeywords=[2]{pow,sqrt,abs,exp,log},
emph={BellmanFord,FloydWarshall,StronglyConnectedComp,PageRank,BFS,MarkovCluster},
literate=
{@}{{\glamguide}}2
{min=}{{\textcolor{glamAcc}{min=}}}4
{+=}{{\textcolor{glamAcc}{+=}}}2
{|=}{{\textcolor{glamAcc}{|=}}}2
{or=}{{\textcolor{glamAcc}{or=}}}3
{0}{{\textcolor{glamNum}{0}}}1
{1}{{\textcolor{glamNum}{1}}}1
{2}{{\textcolor{glamNum}{2}}}1
}
\newcommand{\ppSize}{\fontsize{6.5}{7.6}\selectfont}
\newcommand{\ppS}{\hphantom{x}}
\newcommand{\ppNo}[1]{\makebox[1.3em][r]{\textcolor{ppLN}{#1}}\hspace{0.5em}}
\newcommand{\ppC}[2]{\noindent\ppNo{#1}\makebox[\dimexpr\linewidth-1.8em\relax][l]{\strut#2}\par}
\newcommand{\ppX}[2]{\noindent\ppNo{#1}\colorbox{ppShade}{\makebox[\dimexpr\linewidth-1.8em\relax][l]{\strut#2}}\par}
\newcommand{\ppCc}[1]{\ppC{}{#1}}
\newcommand{\ppXc}[1]{\ppX{}{#1}}
\iflatexml
\renewcommand{\ppSize}{\scriptsize}
\renewcommand{\ppS}{~}
\renewcommand{\ppNo}[1]{\ifx\relax#1\relax~~\else\ifnum#1<10 ~\fi\textcolor{ppLN}{#1}\fi~}
\newcommand{\ppTT}[1]{\lxWithClass{ltx_font_typewriter}{#1}}
\let\ppTextColor\textcolor
\renewcommand{\textcolor}[2]{\ppTT{\ppTextColor{#1}{#2}}}
\renewcommand{\ppC}[2]{\ppNo{#1}#2\newline}
\renewcommand{\ppX}[2]{\ppNo{#1}\colorbox{ppShade}{\ppTT{#2}}\newline}
\fi
\iflatexml
\newenvironment{ppPanel}[1]{%
  \refstepcounter{subfigure}%
  \def\caption##1{\par\centering(\thesubfigure)~##1\par}}%
  {}
\newcommand{\ppRowStart}{\begin{tabular}{@{}p{0.58\textwidth}@{\hspace{1em}}p{0.40\textwidth}@{}}}
\newcommand{\ppRowSep}{&}
\newcommand{\ppRowEnd}{\end{tabular}}
\else
\newenvironment{ppPanel}[1]{\begin{subfigure}[t]{#1}}{\end{subfigure}}
\newcommand{\ppRowStart}{}
\newcommand{\ppRowSep}{\hfill}
\newcommand{\ppRowEnd}{}
\fi
\ppRowStart
\begin{ppPanel}{0.58\textwidth}
\noindent\rule{\linewidth}{0.6pt}\par
{\ttfamily\ppSize\offinterlineskip\parskip=0pt\vspace{2pt}\iflatexml\raggedright\fi
\ppC{1}{\textcolor{ppKW}{GrB\symbol{95}Index}\ppS{}nq\ppS{}=\ppS{}\textcolor{ppNum}{1}\ppS{};}
\ppX{2}{\textcolor{ppKW}{double}\ppS{}alpha\ppS{}=\ppS{}\textcolor{ppNum}{8.0},\ppS{}beta1\ppS{}=\ppS{}\textcolor{ppNum}{8.0},\ppS{}beta2\ppS{}=\ppS{}\textcolor{ppNum}{512.0}\ppS{};}
\ppX{3}{\textcolor{ppKW}{int64\symbol{95}t}\ppS{}n\symbol{95}over\symbol{95}beta1\ppS{}=\ppS{}(\textcolor{ppKW}{int64\symbol{95}t})\ppS{}(((\textcolor{ppKW}{double})\ppS{}n)\ppS{}/\ppS{}beta1)\ppS{};}
\ppX{4}{\textcolor{ppKW}{int64\symbol{95}t}\ppS{}n\symbol{95}over\symbol{95}beta2\ppS{}=\ppS{}(\textcolor{ppKW}{int64\symbol{95}t})\ppS{}(((\textcolor{ppKW}{double})\ppS{}n)\ppS{}/\ppS{}beta2)\ppS{};}
\ppX{5}{\textcolor{ppKW}{bool}\ppS{}do\symbol{95}push\ppS{}=\ppS{}\textcolor{ppKW}{true},\ppS{}any\symbol{95}pull\ppS{}=\ppS{}\textcolor{ppKW}{false}\ppS{};}
\ppX{6}{\textcolor{ppKW}{GrB\symbol{95}Index}\ppS{}last\symbol{95}nq\ppS{}=\ppS{}\textcolor{ppNum}{0}\ppS{};}
\ppX{7}{\textcolor{ppKW}{int64\symbol{95}t}\ppS{}edges\symbol{95}unexplored\ppS{}=\ppS{}nvals\ppS{};}
\ppC{8}{\textcolor{ppKW}{GrB\symbol{95}Vector}\ppS{}mask\ppS{}=\ppS{}v\ppS{};}
\ppC{9}{\textcolor{ppKW}{for}\ppS{}(\textcolor{ppKW}{int64\symbol{95}t}\ppS{}nvisited\ppS{}=\ppS{}\textcolor{ppNum}{1},\ppS{}k\ppS{}=\ppS{}\textcolor{ppNum}{1}\ppS{};\ppS{}nvisited\ppS{}\symbol{60}\ppS{}n\ppS{};}
\ppCc{\ppS{}\ppS{}\ppS{}\ppS{}\ppS{}nvisited\ppS{}+=\ppS{}nq,\ppS{}k++)\ppS{}\symbol{123}}
\ppX{10}{\ppS{}\ppS{}\textcolor{ppKW}{if}\ppS{}(push\symbol{95}pull)\ppS{}\symbol{123}}
\ppX{11}{\ppS{}\ppS{}\ppS{}\ppS{}\textcolor{ppKW}{if}\ppS{}(do\symbol{95}push)\ppS{}\symbol{123}}
\ppX{12}{\ppS{}\ppS{}\ppS{}\ppS{}\ppS{}\ppS{}\textcolor{ppKW}{bool}\ppS{}growing\ppS{}=\ppS{}nq\ppS{}\symbol{62}\ppS{}last\symbol{95}nq,\ppS{}switch\symbol{95}to\symbol{95}pull\ppS{}=\ppS{}\textcolor{ppKW}{false}\ppS{};}
\ppX{13}{\ppS{}\ppS{}\ppS{}\ppS{}\ppS{}\ppS{}\textcolor{ppKW}{if}\ppS{}(edges\symbol{95}unexplored\ppS{}\symbol{60}\ppS{}n)\ppS{}push\symbol{95}pull\ppS{}=\ppS{}\textcolor{ppKW}{false}\ppS{};}
\ppX{14}{\ppS{}\ppS{}\ppS{}\ppS{}\ppS{}\ppS{}\textcolor{ppKW}{else}\ppS{}\textcolor{ppKW}{if}\ppS{}(any\symbol{95}pull)\ppS{}switch\symbol{95}to\symbol{95}pull\ppS{}=}
\ppXc{\ppS{}\ppS{}\ppS{}\ppS{}\ppS{}\ppS{}\ppS{}\ppS{}\ppS{}\ppS{}(growing\ppS{}\symbol{38}\symbol{38}\ppS{}nq\ppS{}\symbol{62}\ppS{}n\symbol{95}over\symbol{95}beta1)\ppS{};}
\ppX{15}{\ppS{}\ppS{}\ppS{}\ppS{}\ppS{}\ppS{}\textcolor{ppKW}{else}\ppS{}\symbol{123}}
\ppX{16}{\ppS{}\ppS{}\ppS{}\ppS{}\ppS{}\ppS{}\ppS{}\ppS{}\textcolor{ppFN}{GrB\symbol{95}assign}\ppS{}(w,\ppS{}q,\ppS{}\textcolor{ppKW}{NULL},\ppS{}Degree,\ppS{}GrB\symbol{95}ALL,\ppS{}n,\ppS{}GrB\symbol{95}DESC\symbol{95}RS)\ppS{};}
\ppX{17}{\ppS{}\ppS{}\ppS{}\ppS{}\ppS{}\ppS{}\ppS{}\ppS{}\textcolor{ppKW}{int64\symbol{95}t}\ppS{}edges\symbol{95}in\symbol{95}frontier\ppS{}=\ppS{}\textcolor{ppNum}{0}\ppS{};}
\ppX{18}{\ppS{}\ppS{}\ppS{}\ppS{}\ppS{}\ppS{}\ppS{}\ppS{}\textcolor{ppFN}{GrB\symbol{95}reduce}\ppS{}(\symbol{38}edges\symbol{95}in\symbol{95}frontier,\ppS{}\textcolor{ppKW}{NULL},}
\ppXc{\ppS{}\ppS{}\ppS{}\ppS{}\ppS{}\ppS{}\ppS{}\ppS{}\ppS{}\ppS{}\ppS{}\ppS{}\ppS{}\ppS{}\ppS{}\ppS{}\ppS{}\ppS{}\ppS{}\ppS{}GrB\symbol{95}PLUS\symbol{95}MONOID\symbol{95}INT64,\ppS{}w,\ppS{}\textcolor{ppKW}{NULL})\ppS{};}
\ppX{19}{\ppS{}\ppS{}\ppS{}\ppS{}\ppS{}\ppS{}\ppS{}\ppS{}edges\symbol{95}unexplored\ppS{}-=\ppS{}edges\symbol{95}in\symbol{95}frontier\ppS{};}
\ppX{20}{\ppS{}\ppS{}\ppS{}\ppS{}\ppS{}\ppS{}\ppS{}\ppS{}switch\symbol{95}to\symbol{95}pull\ppS{}=\ppS{}growing\ppS{}\symbol{38}\symbol{38}}
\ppXc{\ppS{}\ppS{}\ppS{}\ppS{}\ppS{}\ppS{}\ppS{}\ppS{}\ppS{}\ppS{}(edges\symbol{95}in\symbol{95}frontier\ppS{}\symbol{62}\ppS{}(edges\symbol{95}unexplored\ppS{}/\ppS{}alpha))\ppS{};}
\ppX{21}{\ppS{}\ppS{}\ppS{}\ppS{}\ppS{}\ppS{}\symbol{125}}
\ppX{22}{\ppS{}\ppS{}\ppS{}\ppS{}\ppS{}\ppS{}\textcolor{ppKW}{if}\ppS{}(switch\symbol{95}to\symbol{95}pull)\ppS{}do\symbol{95}push\ppS{}=\ppS{}\textcolor{ppKW}{false}\ppS{};}
\ppX{23}{\ppS{}\ppS{}\ppS{}\ppS{}\symbol{125}\ppS{}\textcolor{ppKW}{else}\ppS{}\symbol{123}}
\ppX{24}{\ppS{}\ppS{}\ppS{}\ppS{}\ppS{}\ppS{}\textcolor{ppKW}{bool}\ppS{}shrinking\ppS{}=\ppS{}nq\ppS{}\symbol{60}\ppS{}last\symbol{95}nq\ppS{};}
\ppX{25}{\ppS{}\ppS{}\ppS{}\ppS{}\ppS{}\ppS{}\textcolor{ppKW}{if}\ppS{}(shrinking\ppS{}\symbol{38}\symbol{38}\ppS{}(nq\ppS{}\symbol{60}=\ppS{}n\symbol{95}over\symbol{95}beta2))\ppS{}do\symbol{95}push\ppS{}=\ppS{}\textcolor{ppKW}{true}\ppS{};}
\ppX{26}{\ppS{}\ppS{}\ppS{}\ppS{}\symbol{125}}
\ppX{27}{\ppS{}\ppS{}\ppS{}\ppS{}any\symbol{95}pull\ppS{}=\ppS{}any\symbol{95}pull\ppS{}\symbol{124}\symbol{124}\ppS{}(!do\symbol{95}push)\ppS{};}
\ppX{28}{\ppS{}\ppS{}\symbol{125}}
\ppX{29}{\ppS{}\ppS{}\textcolor{ppKW}{if}\ppS{}(do\symbol{95}push)\ppS{}\symbol{123}}
\ppX{30}{\ppS{}\ppS{}\ppS{}\ppS{}\textcolor{ppFN}{LG\symbol{95}SET\symbol{95}FORMAT\symbol{95}HINT}\ppS{}(q,\ppS{}LG\symbol{95}SPARSE)\ppS{};}
\ppC{31}{\ppS{}\ppS{}\ppS{}\ppS{}\textcolor{ppFN}{GrB\symbol{95}vxm}\ppS{}(q,\ppS{}mask,\ppS{}\textcolor{ppKW}{NULL},\ppS{}semiring,\ppS{}q,\ppS{}A,\ppS{}GrB\symbol{95}DESC\symbol{95}RSC)\ppS{};}
\ppX{32}{\ppS{}\ppS{}\symbol{125}\ppS{}\textcolor{ppKW}{else}\ppS{}\symbol{123}}
\ppX{33}{\ppS{}\ppS{}\ppS{}\ppS{}\textcolor{ppFN}{LG\symbol{95}SET\symbol{95}FORMAT\symbol{95}HINT}\ppS{}(q,\ppS{}LG\symbol{95}BITMAP)\ppS{};}
\ppX{34}{\ppS{}\ppS{}\ppS{}\ppS{}\textcolor{ppFN}{GrB\symbol{95}mxv}\ppS{}(q,\ppS{}mask,\ppS{}\textcolor{ppKW}{NULL},\ppS{}semiring,\ppS{}AT,\ppS{}q,\ppS{}GrB\symbol{95}DESC\symbol{95}RSC)\ppS{};}
\ppX{35}{\ppS{}\ppS{}\symbol{125}}
\ppX{36}{\ppS{}\ppS{}last\symbol{95}nq\ppS{}=\ppS{}nq\ppS{};}
\ppC{37}{\ppS{}\ppS{}\textcolor{ppFN}{GrB\symbol{95}Vector\symbol{95}nvals}\ppS{}(\symbol{38}nq,\ppS{}q)\ppS{};}
\ppC{38}{\ppS{}\ppS{}\textcolor{ppKW}{if}\ppS{}(nq\ppS{}==\ppS{}\textcolor{ppNum}{0})\ppS{}\textcolor{ppKW}{break}\ppS{};}
\ppC{39}{\ppS{}\ppS{}\textcolor{ppFN}{GrB\symbol{95}assign}\ppS{}(v,\ppS{}q,\ppS{}\textcolor{ppKW}{NULL},\ppS{}k,\ppS{}GrB\symbol{95}ALL,\ppS{}n,\ppS{}GrB\symbol{95}DESC\symbol{95}S)\ppS{};}
\ppC{40}{\symbol{125}}
\vspace{2pt}}
\noindent\rule{\linewidth}{0.6pt}\par
\caption{LAGraph}
\label{fig:lagraph-bfs-pushpull}
\end{ppPanel}\ppRowSep%
\begin{ppPanel}{0.40\textwidth}
\definecolor{glamKW}{RGB}{0,70,160}      
\definecolor{glamName}{RGB}{140,20,90}   
\definecolor{glamAcc}{RGB}{115,70,165}   
\definecolor{glamTy}{RGB}{0,0,0}    
\definecolor{glamText}{gray}{0.12}       
\definecolor{glamGuide}{gray}{0.75}      
\lstdefinelanguage{GLAM}{
  sensitive=true,
  alsoother={@},  
  morekeywords={function,while,end,return,if,else,for,break,fixpoint},
  morekeywords=[2]{Tensor,size,transpose,arange,outdegree,nnz},
  morekeywords=[3]{where,min,max,first,second,secondi,udiv,splitmix64,xorshift64,
    pow,sqrt,abs,exp,log},
  morekeywords=[4]{Scalar,Dense,SparseList,SparseByteMap,SparseHash,Element},
  emph={BFS},
  literate=
    {@}{{\glamguide}}2
}
\lstset{
language=GLAM,
basicstyle=\ppSize\ttfamily\color{glamText},
keywordstyle=\color{glamKW}\bfseries,
keywordstyle=[2]\color{glamAcc},
keywordstyle=[3]\color{glamAcc},
keywordstyle=[4]\color{glamTy},
emphstyle=\color{glamName},
columns=flexible,
keepspaces=true,
xleftmargin=0pt,
aboveskip=2pt,
belowskip=0pt,
breaklines=true,
breakatwhitespace=true,
frame=none
}
\iflatexml\lstset{breaklines=false,basicstyle=\footnotesize\ttfamily\color{glamText}}\fi
\lstdefinestyle{glamfmt}{keywordstyle=[2]\color{glamTy}, aboveskip=0pt}
\noindent\rule{\linewidth}{0.6pt}\par
\begin{lstlisting}
function BFS(G, source)
@n = size(G,0)
@frnt = Tensor(n)
@dist = Tensor(n)
@unvis = Tensor(n)
@frnt[source[]] = true
@unvis[i] = true
@lvl[] = 1
@active[] = true
@while active[]
@@dist[i] = dist[i] | (frnt[i] * lvl[])
@@unvis[i] = unvis[i] and not frnt[i]
@@frnt[j] or= frnt[i] and G[i,j] and unvis[j]
@@lvl[] = lvl[] + 1
@@active[] or= frnt[i]
@end
@return dist
end
\end{lstlisting}
\vspace{7.6pt}
\iflatexml
\begin{lstlisting}[style=glamfmt]
G: Tensor(Dense(SparseList(Element(false))))
frnt: Tensor(SparseByteMap(Element(false)))
    | Tensor(Dense(Element(false)))
dist: Tensor(Dense(Element(0)))
unvis: Tensor(Dense(Element(false)))
     | Tensor(SparseByteMap(Element(false)))
source: Scalar(0)  lvl: Scalar(0)
active: Scalar(false)  n: Scalar(0)
\end{lstlisting}
\else
\begin{lstlisting}[style=glamfmt]
G: Tensor(Dense(SparseList(Element(false))))
frnt: Tensor(SparseByteMap(Element(false))) | Tensor(Dense(Element(false)))
dist: Tensor(Dense(Element(0)))
unvis: Tensor(Dense(Element(false))) | Tensor(SparseByteMap(Element(false)))
source: Scalar(0)  lvl: Scalar(0)
active: Scalar(false)  n: Scalar(0)
\end{lstlisting}
\fi
\noindent\rule{\linewidth}{0.6pt}\par
\caption{GLAM}
\label{fig:glam-bfs}
\end{ppPanel}\ppRowEnd
\caption{BFS in (a) LAGraph and (b) GLAM. In (a), the shaded regions represent boilerplate that must be added to standard BFS to implement push-pull optimization. While it complicates the code, the push-pull implementation provides $1.4\times$ geometric mean speedup over the unoptimized implementation. Results from section \ref{sec:results}}.
\vspace{-15pt}
\label{fig:lagraph-bfs-pushpull-diff}
\end{figure*}

As an example of a well-known graph-linear-algebraic approach, GraphBLAS \cite{kepner2016mathematical,davis2023algorithm,lagraph2019} has made great strides toward better graph kernels. However, GraphBLAS code still suffers from the complexity-performance tradeoff. For example, Figure \ref{fig:lagraph-bfs-pushpull} presents a BFS algorithm in GraphBLAS. The unshaded region shows the standard BFS kernel, while the combined unshaded and shaded areas shows BFS with the push-pull optimization. The boilerplate significantly increases the complexity, but it also contributes up to a 1.4$\times$ improvement over the standard version. Similarly, for Bellman-Ford, the active vertex mask optimization produces up to 5$\times$ speedup over the standard implementation. Despite these gains, GraphBLAS lacks first-class support for optimizations, leaving this responsibility to users. While existing literature records the benefits of push-pull with BFS and active vertex masking in Bellman-Ford, it’s unclear whether these optimizations can be ported to cases where they have not been used before. Our DSL, GLAM, attempts to address these gaps in complexity, performance, and generality.

GLAM is a declarative language for representing graph algorithms in the language of linear algebra. The language uses a simple syntax of einsums, sequential control flow, and fixed point loops to represent a wide range of graph algorithms concisely (Figure \ref{fig:glam-sample} and Appendix \ref{app:graph-algos}). The language’s simple yet expressive nature allows it to represent complex optimizations as program transformations. We generalize three such optimizations: active sets, push-pull, and $\Delta$-stepping. We formulate these generalizations as three compiler passes, allowing GLAM to provide first-class support for optimizations. Supporting optimizations in this manner provides three key advantages. First, algorithms can be expressed concisely, without the boilerplate typically required for their optimization. Second, GLAM can automatically infer optimized programs, even outside the contexts for which the optimizations were originally designed. For example, the push-pull approach extends naturally to Betweenness Centrality. Third, multiple optimizations can be composed together seamlessly. Section \ref{sec:results} shows that applying both $\Delta$-stepping and active-set optimization together produces large performance gains for Single-source shortest path (SSSP) and Multi-source shortest path kernels.

This paper makes the following contributions:

\begin{enumerate}
\item We introduce GLAM\footnote{The GLAM code is open-sourced at \url{https://github.com/finch-tensor/glam}}, a novel declarative language that combines sequential control flow and fixed point loops with Einsum-style collective operations to represent temporal dependencies and data-parallel portions of the algorithm, respectively.
\item We automate prior graph optimizations with three new compiler passes, generalizing these optimizations beyond their original applications. The active-sets pass automates a masking approach from Bellman-Ford, the push-pull pass automates loop-ordering heuristics from Breadth-first search, and the $\Delta$-stepping pass automates splitting computation into buckets as in Delta-stepping SSSP.
\item We implement a compiler for GLAM that combines compiled sparse tensor kernels with a lightweight runtime to facilitate buffer reuse and sparsity based buffer format swapping.
\item We evaluate GLAM against state-of-the-art implementations and show that its kernels are competitive while using 5.5$\times$ fewer lines of code.
\end{enumerate}

\section{Background}

Improvements in sparse array computation have enabled efficient computation for sparse graphs. This has driven the use of array-based representations of sparse graphs and their processing through linear algebra. Graph algorithms can be compactly and easily represented using matrix operations, which can be parallelized and optimized based on data access patterns ~\cite{kepner2011graph}. Matrix multiplication is the cornerstone of these algorithms; it performs element-wise multiplication followed by an addition-based reduction. To express a wider set of graph algorithms, matrix multiplication is generalized to operations over semirings. This allows substituting multiplication and addition with other operations that satisfy the same properties.

Semirings ~\cite{golan2003semirings} define generalized multiplication and addition operations over a set. A semiring $(S,\oplus,\otimes,0_S,1_S)$ satisfies the following properties

\begin{enumerate}

\item $\oplus: S \times S \rightarrow S$ and $\otimes: S \times S \rightarrow S$
\item $\oplus$ is associative and commutative
\item $\otimes$ is commutative and it distributes over $\oplus$
\item $0_S$ and $1_S$ are the identity of $\oplus$ and $\otimes$ respectively. \item $0_S$ is the annihilator of $\otimes$.

\end{enumerate}

Semirings are useful in graph computations because the same matrix-vector/matrix-matrix computation can mean different things depending on the semiring. For example, matrix-vector product with the $(+, \text{min})$ semiring is used in shortest-path computation. In contrast, the same matrix-vector product with the $(+,*)$ semiring is used in page rank computation.

GraphBLAS ~\cite{kepner2016mathematical} is a sparse linear algebra specification for developing graph analytics kernels. The GraphBLAS specification defines a small set of primitives that can represent graph algorithms in linear algebra. SuiteSparse GraphBLAS ~\cite{davis2023algorithm} is a reference implementation of the specification. It provides a full set of matrix operations in the same semiring algebra, which developers can use to implement graph algorithms efficiently. LAGraph ~\cite{lagraph2019} is a collection of graph algorithms built using SuiteSparse GraphBLAS primitives.

\begin{figure*}[!tp]
  \centering
  \vspace*{3em}
  \definecolor{glamKW}{RGB}{0,70,160}      
  \definecolor{glamName}{RGB}{140,20,90}   
  \definecolor{glamAcc}{RGB}{115,70,165}   
  \definecolor{glamTy}{RGB}{0,0,0}    
  \definecolor{glamText}{gray}{0.12}       
  \definecolor{glamGuide}{gray}{0.75}      
  \lstdefinelanguage{GLAM}{
    sensitive=true,
    alsoother={@},  
    morekeywords={function,while,end,return,if,else,fixpoint},
    morekeywords=[2]{Tensor,size,transpose,arange,outdegree},
    morekeywords=[3]{where,min,max,first,second,secondi,udiv,splitmix64,xorshift64,
      pow,sqrt,abs,exp,log},
    morekeywords=[4]{Scalar,Dense,SparseList,SparseByteMap,SparseHash,Element},
    emph={BellmanFord,FloydWarshall,KCore,PageRank,MSSP},
    literate=
      {@}{{\glamguide}}2
  }
  \lstset{
    language=GLAM,
    basicstyle=\glamcodesize\ttfamily\color{glamText},
    keywordstyle=\color{glamKW}\bfseries,
    keywordstyle=[2]\color{glamAcc},
    keywordstyle=[3]\color{glamAcc},
    keywordstyle=[4]\color{glamTy},
    emphstyle=\color{glamName},
    columns=flexible,
    keepspaces=true,
    aboveskip=0pt,
    belowskip=0pt,
    breaklines=true,
    breakatwhitespace=true
  }
  \lstdefinestyle{glamfmt}{keywordstyle=[2]\color{glamTy}}
  \providecommand{\glamgap}{\vspace{7.5pt}}
  \tcbset{glambox/.style={
    colback=gray!4, colframe=glamGuide,
    boxrule=0.4pt, arc=2pt,
    boxsep=0pt, left=10pt, right=10pt, top=8pt, bottom=8pt,
    equal height group=#1
  }}
  \begin{subfigure}[t]{0.36\textwidth}
\begin{tcolorbox}[glambox=glamrow1]
\begin{lstlisting}
function BellmanFord(G, source)
@n = size(G,0)
@D = Tensor(n)
@D_new = Tensor(n)
@D[source[]] = 0.0
@fixpoint(D)
@@D_new[j] min= D[i] + G[i,j]
@@D[i] = min(D[i], D_new[i])
@end
@return D
end
\end{lstlisting}
\glamgap
\begin{lstlisting}[style=glamfmt]
G:Tensor(Dense(SparseList(Element(Inf))))
D:Tensor(Dense(Element(Inf)))
D_new:Tensor(Dense(Element(Inf)))
source: Scalar(0)  n: Scalar(0)
\end{lstlisting}
\end{tcolorbox}
  \end{subfigure}\hspace{2em}%
  \begin{subfigure}[t]{0.40\textwidth}
\begin{tcolorbox}[glambox=glamrow1]
\begin{lstlisting}
function MSSP(G, S)
@m = size(S,0)
@n = size(G,0)
@D = Tensor(m, n)
@D_new = Tensor(m, n)
@D[k,j] = where(S[k,j], 0.0, Inf)
@fixpoint(D)
@@D_new[k,j] min= D[k,i] + G[i,j]
@@D[k,i] = min(D_new[k,i], D[k,i])
@end
@return D
end
\end{lstlisting}
\glamgap
\begin{lstlisting}[style=glamfmt]
G:Tensor(Dense(SparseList(Element(Inf))))
S:Tensor(Dense(SparseList(Element(false))))
D:Tensor(Dense(Dense(Element(Inf))))
D_new:Tensor(Dense(Dense(Element(Inf))))
m: Scalar(0)  n: Scalar(0)
\end{lstlisting}
\end{tcolorbox}
\end{subfigure}

  \vspace{1.5em}

  \begin{subfigure}[t]{0.42\textwidth}
\begin{tcolorbox}[glambox=glamrow2]
\begin{lstlisting}
function PageRank(G, damp, tol, maxit)
@n = size(G,0)
@rank = Tensor(n)
@w = Tensor(n)
@new = Tensor(n)
@deg[i] += G[i,j]
@deg[i] = max(deg[i], 1) / damp[]
@tele[] = (1.0 - damp[]) / n[]
@rank[i] = 1.0
@rank[i] = rank[i] / n[]
@diff[] = 1.0
@it[] = 0
@while(it[] < maxit[] and diff[] > tol[])
@@w[i] = rank[i] / deg[i]
@@new[j] += G[i,j] * w[i]
@@new[i] = new[i] + tele[]
@@diff[] += abs(rank[i] - new[i])
@@rank[i] = new[i]
@@it[] = it[] + 1
@end
@return rank
end
\end{lstlisting}
\glamgap
\begin{lstlisting}[style=glamfmt]
G:Tensor(Dense(SparseList(Element(false))))
deg: Tensor(Dense(Element(0.0)))
rank: Tensor(Dense(Element(0.0)))
w: Tensor(Dense(Element(0.0)))
new: Tensor(Dense(Element(0.0)))
damp: Scalar(0.0)  tol: Scalar(0.0)
tele: Scalar(0.0)  diff: Scalar(0.0)
maxit: Scalar(0)  it: Scalar(0)  n: Scalar(0)
\end{lstlisting}
\end{tcolorbox}
  \end{subfigure}\hspace{2em}%
  \begin{subfigure}[t]{0.42\textwidth}
\begin{tcolorbox}[glambox=glamrow2]
\begin{lstlisting}
function KCore(G, k)
@n = size(G,0)
@deg = Tensor(n)
@rem = Tensor(n)
@front = Tensor(n)
@delta = Tensor(n)
@core = Tensor(n)
@deg[i] += G[i,j]
@rem[i] = deg[i] > 0
@front[i] = rem[i] and (deg[i] < k[])
@cnt[] += front[i]
@while(cnt[] > 0)
@@rem[i] = rem[i] and not front[i]
@@delta[j] += front[i] and G[i,j]
@@deg[i] = where(rem[i], deg[i] - delta[i], 0)
@@front[i] = rem[i] and (deg[i] < k[])
@@cnt[] += front[i]
@end
@core[i] = where(rem[i], k[], 0)
@return core
end
\end{lstlisting}
\glamgap
\begin{lstlisting}[style=glamfmt]
G:Tensor(Dense(SparseList(Element(false))))
front:Tensor(SparseByteMap(Element(false)))
rem:Tensor(Dense(Element(false)))
deg: Tensor(Dense(Element(0)))
delta: Tensor(Dense(Element(0)))
core: Tensor(Dense(Element(0)))
k: Scalar(0)  n: Scalar(0)  cnt: Scalar(0)
\end{lstlisting}
\end{tcolorbox}
  \end{subfigure}

  \vspace{1em}
  \caption{Popular graph algorithms represented in GLAM}
  \label{fig:glam-sample}
\end{figure*}

\section{Overview}

An input program written in the GLAM language (section \ref{sec:glam-language}) is parsed into the GLAM IR. Several optimizations can be applied to this IR, including three novel optimizations: active sets (\ref{sec:active-set}), push-pull (\ref{sec:push-pull}), and $\Delta$-stepping (\ref{sec:delta-step}). The optimized program is then compiled with Sparse Tensor Compiler to obtain the final program.

\begin{figure}[H]
    \centering
    \includegraphics[width=0.8\textwidth]{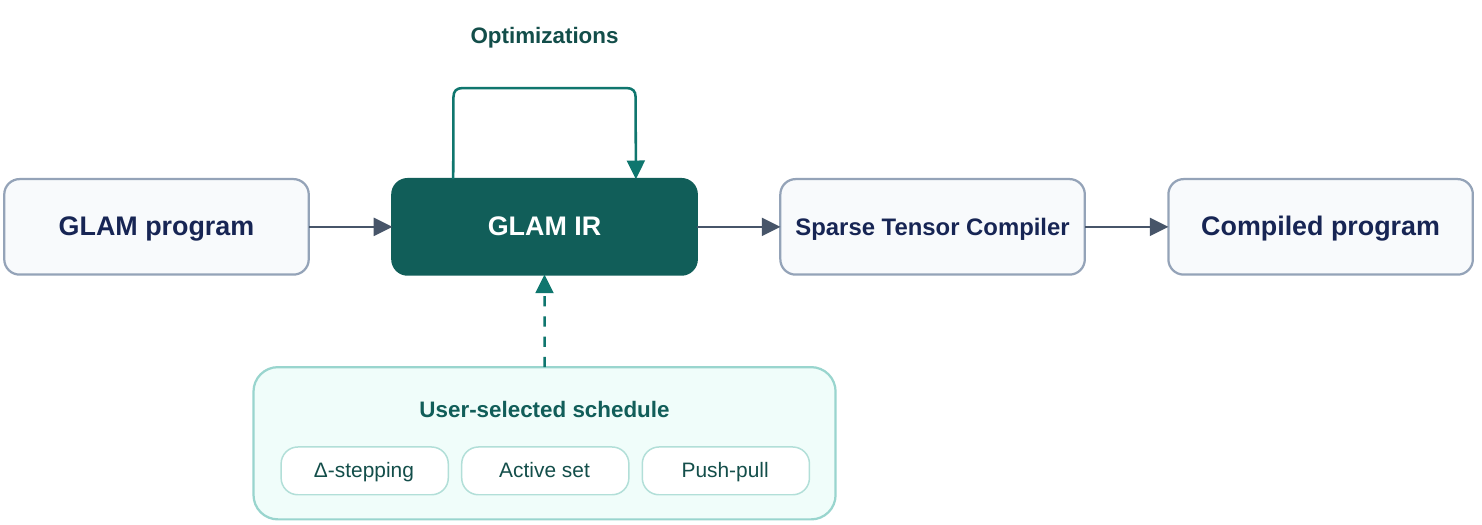}
    \caption{GLAM Compiler}
    \label{fig:glam-process-diagram}
\end{figure}

\section{GLAM Language}
\label{sec:glam-language}

\begin{figure*}
    \centering
  \definecolor{glamHL}{RGB}{214,232,206}                     
  \newcommand{\gk}[1]{\mathtt{#1}}                          
  \newcommand{\gcat}[1]{\text{#1}}                          
  \newcommand{\ghl}[1]{{\setlength{\fboxsep}{1.5pt}\colorbox{glamHL}{$#1$}}} 
  \scriptsize
  \renewcommand{\arraystretch}{1.35}
  $\begin{array}{c}
    T \in \gcat{Tensor} \qquad i \in \gcat{Index} \qquad c \in \gcat{Literal} \qquad
    f \in \gcat{Name} \qquad \odot \in \gcat{Operator} \qquad Q\in \gcat{Format}
  \end{array}$
  \par\vspace{6pt}
  \begin{minipage}[t]{0.45\textwidth}
  \centering
    $\begin{array}[t]{@{}l@{\;\;}c@{\;\;}l@{}}
      P \in \gcat{Program}      & ::= & f(T_1,\ldots,T_n)\;S^{*}\;\gk{end}\;D^{*} \\
      D \in \gcat{FormatDecl}   & ::= & T:Q \ (| \ Q)^{*} \\
      S \in \gcat{Statement}    & ::= & C \mid W \mid F \mid I \mid E \mid J \\
      C \in \gcat{Call}         & ::= & T = f(a_1,\ldots,a_n) \quad a_k \in \{T,c\} \\
      W \in \gcat{WhileLoop}    & ::= & \gk{while}\; (e)\; S^{*}\; \gk{end} \\
      F \in \gcat{FixpointLoop} & ::= & \gk{fixpoint}(T_1, \ldots, T_n)\; S^{*}\; \gk{end}
    \end{array}$
  \end{minipage}\hspace{1em}
  \begin{minipage}[t]{0.45\textwidth}
  \centering
    $\begin{array}[t]{@{}l@{\;\;}c@{\;\;}l@{}}
      I \in \gcat{IfElse}       & ::= & \gk{if}\; (e)\; S^{*}\; \gk{else}\; S^{*}\; \gk{end} \\
      E \in \gcat{Einsum}       & ::= & A \mathrel{\odot{=}} e \mid A = e \\
      J \in \gcat{Jump}         & ::= & \gk{break} \mid \gk{return}\; T \\
      A \in \gcat{Access}       & ::= & T[] \mid T[b_1,\ldots,b_n],\quad b_k \in \{i,T[]\} \\
      e \in \gcat{Expression}   & ::= & d_1 \mid d_1 \odot d_2 \mid \odot(d_1,\dots,d_n) \quad d_k \in \{A,c\}
    \end{array}$
  \end{minipage}
  \caption{GLAM grammar}
  \label{fig:glam-grammar}
\end{figure*}

The grammar of the GLAM language is represented in Figure ~\ref{fig:glam-grammar}. GLAM programs are structured as functions with arguments, a body of statements, and tensor format declarations at the end of each program. Each statement within the function body can be a function call, while loop, fixed point loop, if-else, jump, or einsum. While loops, if-else, and jump statements are control flow constructs that behave in GLAM as they do in other programming languages. 

\textbf{Einsum} provides a compact way to represent linear algebraic expressions using index strings ~\cite{wenig2025syntaxsemanticseinsum}. Array frameworks like NumPy \cite{numpy}, PyTorch \cite{pytorch}, and TensorFlow \cite{tensorflow} all support expressing tensor expressions through einsums. GLAM uses einsums to represent data-parallel regions of code. These statements can represent elementwise operations such as $A[i]=B[i]\mathrel{+} C[i]$, which means each element of $A$ is the sum of the corresponding elements in $B$ and $C$. A reduction can be written as $A[j] \ \texttt{op}=\ B[i,j]$, which accumulates the elements of $B$ along the $i$ dimension into the corresponding entries of $A$ using \texttt{op}. Among GLAM's supported operators, \texttt{where(a,b,c)} is notable; it applies elementwise, selecting the corresponding element of $b$ when $a$ is true and of $c$ otherwise.

\textbf{Call} expressions allow users to call built-in methods such as \texttt{Tensor()} to allocate a new tensor or \texttt{size()} to get the size of a tensor dimension.  

\textbf{Fixed point Loops} allow users to specify that a loop runs till a user-provided list of tensors reach a fixed point and further iterations leave the tensors unchanged. This construct makes programs more concise and is particularly useful for graph algorithms, since many algorithms such as Bellman-Ford, Floyd-Warshall, and Connected Components run until a fixed point. Furthermore, the presence of this construct in the IR allows easy identification of fixed point loops through simple pattern matching, which opens up possibilities for new optimizations (section \ref{sec:delta-step}).

\textbf{Format Declarations} allow users to specify tensor formats in the program. 0-dimensional tensors can be specified as scalars, whereas higher-dimensional tensors must specify the format of each dimension and a fill value. Supported formats include \texttt{Dense}, \texttt{SparseByteMap}, \texttt{SparseList} and \texttt{SparseHash}. Examples of statements within the format declaration block are as follows:

\begin{itemize}
    \item \texttt{Scalar(0)}: Scalar with initial value of 0.
    \item \texttt{Tensor(Dense(SparseList(Element(0))))}: tensor with fill 0, consisting of a \texttt{Dense} followed by a \texttt{SparseList} dimension.
\end{itemize} 

Using the LAGraph implementation of linear algebraic graph algorithms \cite{lagraph2019,beamer-gap-2017,brandes-faster-2001,luby-mis,mcauley-rich-club-2007,scc-min-label,delta-step-lagraph,push-pull-graphblas} as a reference, Figure ~\ref{fig:glam-sample} and Appendix \ref{app:graph-algos} present a list of popular algorithms expressed concisely in the GLAM language.

\section{Optimizations in GLAM}

This section presents the versatility of the GLAM language by detailing compiler rewrites that can optimize the IR.  The optimizations presented in this section focus on optimizing a subset of einsum expressions called semiring einsum expressions. Here we define these expressions and introduce the notation used throughout the paper to prove their properties.

\begin{definition}[Semiring Einsum Expressions]
An einsum expression $A = \oplus_R \bigl(B_1 \otimes B_2 ... \otimes B_n \bigr)$ reducing over indices in set $R$ is a semiring einsum expression if $(\oplus,\otimes, \hat{0},\hat{1})$ form a semiring and tensors $B_i \ \forall i \in \{1,\dots, n\}$ have fill $\hat{0}$ or $\hat{1}$.
\end{definition}

We show that, using properties of operators, semirings and fixed point loops, we can automatically infer the insertion of active sets, choose between push-pull iterations, and use $\Delta$-stepping.

\subsection{Active Set Optimization}
\label{sec:active-set}

\begin{figure*}[t]
  \centering
  \begin{minipage}[b]{0.30\textwidth}
    \centering
    \includegraphics[width=\linewidth]{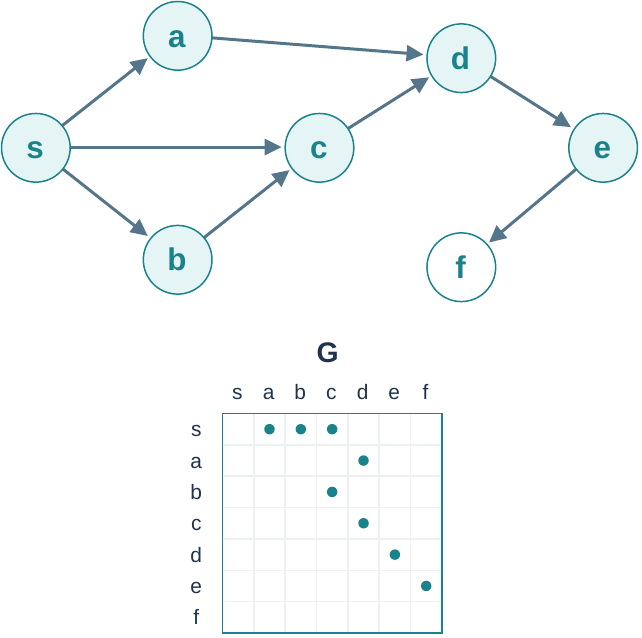}
  \end{minipage}\hfill
  \begin{subfigure}[b]{0.33\textwidth}
    \centering
    \includegraphics[width=\linewidth]{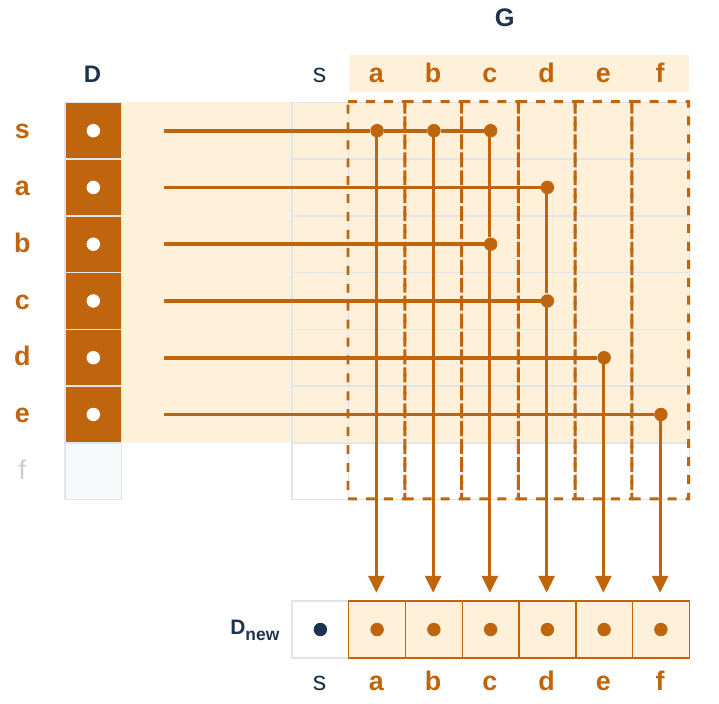}
    \caption{Bellman-Ford}
    \label{fig:bf-plain}
  \end{subfigure}\hfill
  \begin{subfigure}[b]{0.33\textwidth}
    \centering
    \includegraphics[width=\linewidth]{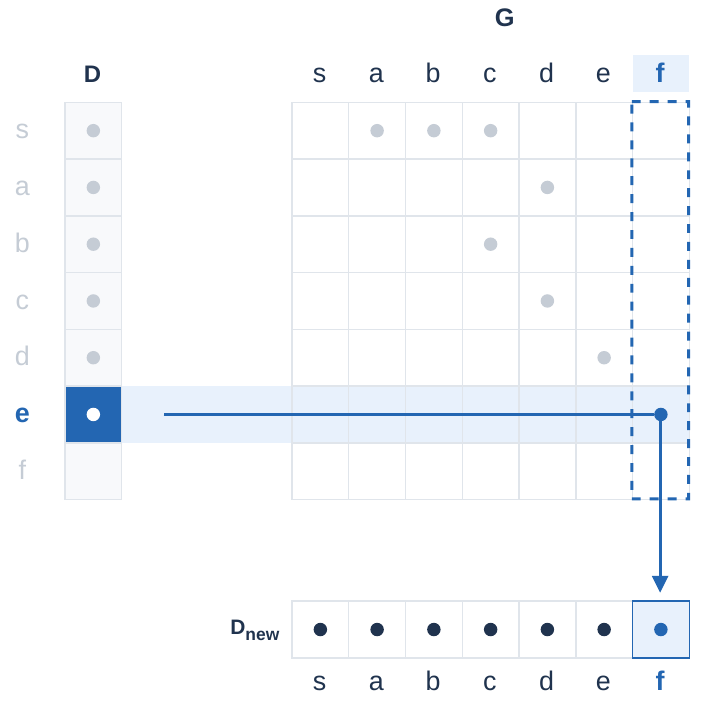}
    \caption{Bellman-Ford with active sets}
    \label{fig:bf-active}
  \end{subfigure}
  \caption{Comparison of work done in the last iteration of Bellman-Ford without and with the active sets. The active set allows (b) to compute the result by relaxing a single edge while (a) relaxes all edges.}
  \label{fig:active-set-example}
\end{figure*}

Consider the graph in Figure \ref{fig:active-set-example}; to find the shortest path from the starting vertex $s$ to all vertices, we can use a single-source shortest path algorithm such as Bellman-Ford (see Figure \ref{fig:glam-sample}). Figure \ref{fig:bf-plain} shows the work done in the last iteration of conventional Bellman-Ford implementations. Although the shortest paths to all nodes except $f$ were settled in previous iterations, the loop relaxes all edges again. This unnecessary recomputation creates a large overhead that compounds as the number of iterations increases. Whereas Figure \ref{fig:bf-active} shows the work that's done if Bellman-Ford is modified to track active vertices. An active set tracks nodes to which shortest paths have changed in the previous iteration and, in the next iteration, only relaxes outgoing edges from these active nodes. Using active sets yields large performance improvements over plain Bellman-Ford, especially on long-diameter graphs that require many iterations with very few shortest distances changing in each iteration. In this section, we generalize active sets beyond Bellman-Ford.

\subsubsection{Generalizing Active Sets}

\begin{definition}[Active Sets]
    For a loop-dependent tensor $A$ where $A_t$ is the value of the tensor at iteration $t$, the active set is defined as

    \[\mathbb{M}(A_t) = (A_{t} \neq A_{t-1}) \]
\end{definition}

\begin{theorem}[Evaluating In-place Semiring Einsums with Active Sets] 
Let $L$ be the set of loop-dependent arguments of an in-place semiring einsum expression $A = A \oplus \bigl(\oplus_R \bigl(B_1 \otimes B_2 ... \otimes B_n \bigr)\bigr)$ being evaluated in a loop. If $\oplus$ is idempotent, the statement can be rewritten as follows

\[\mathbb{P} = \bigvee\limits_{k \in L} \mathbb{M}(B_{k})\]
\[A = A \oplus \bigl(\oplus_R \bigl(\texttt{where}(\mathbb{P}, \hat{1}, \hat{0}) \otimes B_1 ... \otimes B_n \bigr)\bigr)\]
    \label{thm:active-set-general}
\end{theorem}

\begin{proof}

$\mathbb{P}$ is a combined mask of all elements that changed on loop-dependent inputs. For all indices $I$ where $[\mathbb{P}]_I$ is false, the values of the loop-dependent inputs are the same as in the previous iteration, i.e. $[B_1 ... \otimes B_n]_I$ is the same as in the previous iteration. Since $\oplus$ is idempotent, the elements of $A$ are unchanged on all indices $I$. Hence, we can completely mask out the computation at indices $I$.

\end{proof}

Theorem \ref{thm:active-set-general} shows that, on a subset of semiring einsum expressions, it's possible to mask the computation based on the values of the input that have changed since the previous iteration. Here $P$ serves as a mask, and since the non-active entries take the value $\hat{0}$, all computations associated with that element can be ignored because they are annihilated under $\otimes$. In the case of the Bellman-Ford loop, the semiring of the edge relaxation einsum is $(\text{min},+)$ and since the \texttt{min} operator is idempotent, it's possible to insert an active set there. \\

\subsubsection{Active Set Rewrite}

\begin{wrapfigure}[17]{r}{0.47\textwidth}
\vspace{-2em}
  \definecolor{glamKW}{RGB}{0,70,160}      
  \definecolor{glamName}{RGB}{140,20,90}   
  \definecolor{glamAcc}{RGB}{115,70,165}   
  \definecolor{glamTy}{RGB}{115,70,165}    
  \definecolor{glamText}{gray}{0.12}       
  \definecolor{glamGuide}{gray}{0.75}      
  \lstdefinelanguage{GLAM}{
    sensitive=true,
    alsoother={@},  
    morekeywords={function,while,end,return,if,else,for,break,fixpoint},
    morekeywords=[2]{Tensor,size,transpose,arange,outdegree,nnz},
    morekeywords=[3]{where,min,max,first,second,secondi,udiv,splitmix64,xorshift64,
      pow,sqrt,abs,exp,log},
    morekeywords=[4]{Scalar,Dense,SparseList,SparseByteMap,SparseHash,Element},
    emph={BellmanFordWithActiveSets},
    literate=
      {@}{{\glamguide}}2
  }
  \lstset{
    language=GLAM,
    basicstyle=\glamcodesize\ttfamily\color{glamText},
    keywordstyle=\color{glamKW}\bfseries,
    keywordstyle=[2]\color{glamAcc},
    keywordstyle=[3]\color{glamAcc},
    keywordstyle=[4]\color{glamTy},
    emphstyle=\color{glamName},
    columns=flexible,
    keepspaces=true,
    aboveskip=0pt,
    belowskip=0pt,
    breaklines=false
  }
  \begin{tcolorbox}[
    colback=gray!4, colframe=glamGuide,
    boxrule=0.4pt, arc=2pt,
    boxsep=0pt, left=10pt, right=10pt, top=8pt, bottom=8pt
  ]
\begin{lstlisting}
function BellmanFordWithActiveSets(G, source)
@n[] = size(G,0)
@D = Tensor(n), D_new = Tensor(n)
@D[i] = Inf
@D[source[]] = 0.0
@D_prev = Tensor(n), D_active = Tensor(n)
@D_prev[i] = D[i]
@D_new[j] min= D[i] + G[i,j]
@D[i] = min(D[i], D_new[i])
@fixpoint(D)
@@D_active[i] = D_prev[i] != D[i]
@@D_prev[i] = D[i]
@@D_new[j] min= where(D_active[i], 0, Inf)
@@@+ D[i] + G[i,j]
@@D[i] = min(D[i], D_new[i])
@end
@return D
end
\end{lstlisting}
  \end{tcolorbox}
  \vspace{-15pt}
  \caption{Bellman--Ford with active-sets.}
  \label{fig:bf-active-sets}
\end{wrapfigure}

The active set rewrite starts by identifying candidates for active set insertion. Candidates must satisfy two properties: (1) in-place semiring einsum expressions evaluated within a loop; (2) $\oplus$ must be idempotent.

For each loop that contains one or more valid candidates, the loop is peeled so that one iteration of the loop happens before the loop control flow begins. This peeled iteration computes the tensor values at $t=0$ so they can be used to compute active masks for all upcoming iterations. With the loop peeled, the loop body can now be rewritten to compute active sets for inputs, followed by computing a combined mask $\mathbb{P}$, and finally executing the expression with the mask. Figure \ref{fig:bf-active-sets} shows the Bellman-Ford program (original version in Figure \ref{fig:glam-sample}) rewritten to use active sets. Here, the in-place semiring einsum expression computes $D$. The rewrite peels the fixed point loop and modifies the loop body to compute $D_{\text{active}}$, which is then used to mask the computation of $D_{\text{new}}$. \\

\subsection{Push-Pull Optimization}
\label{sec:push-pull}

\begin{figure}[t]
  \centering
  \begin{subfigure}[b]{0.24\textwidth}
    \centering
    \includegraphics[width=\linewidth]{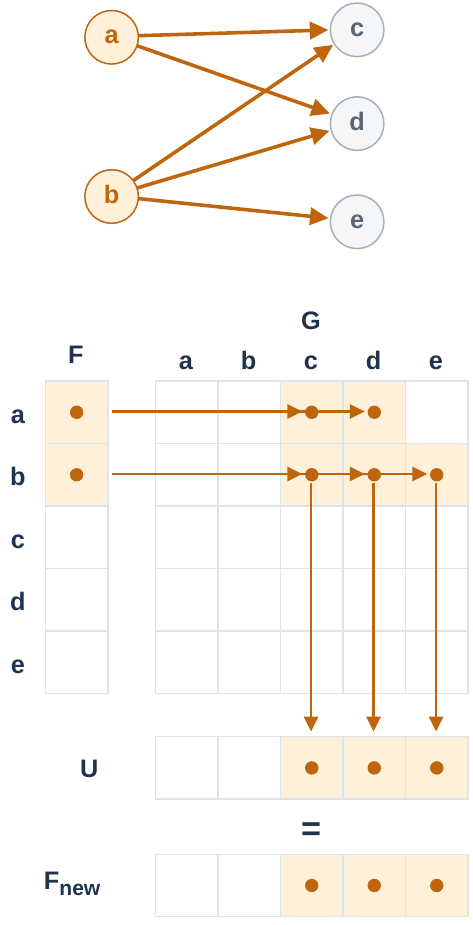}
    \caption{Push}
    \label{fig:push}
  \end{subfigure}%
  \hspace{2em}%
  \begin{subfigure}[b]{0.4\textwidth}
    \centering
    \includegraphics[width=\linewidth]{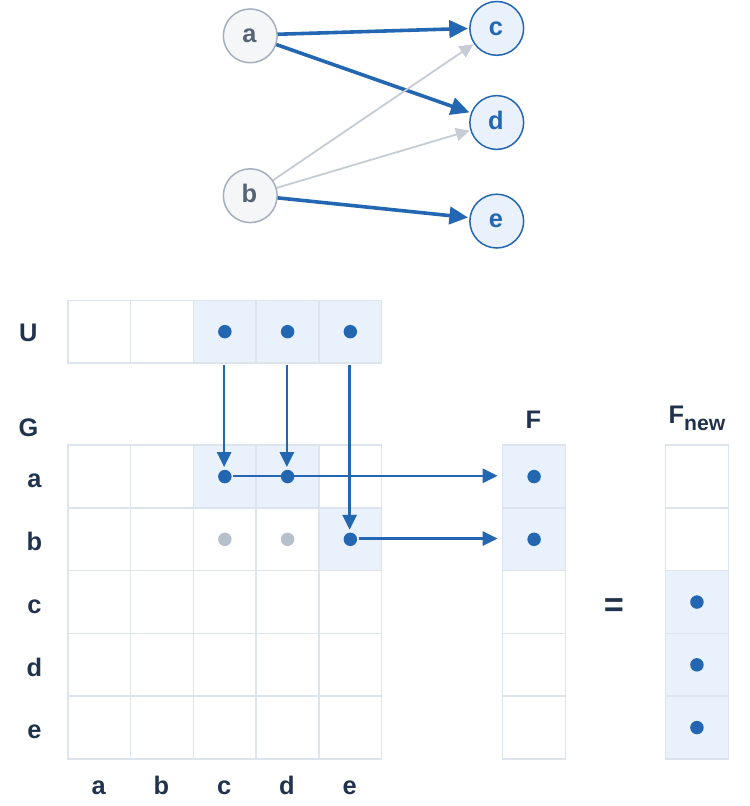}
    \caption{Pull}
    \label{fig:pull}
  \end{subfigure}
  \caption{Push-pull BFS. In (a), all edges with a source in the frontier (F) are examined to identify target nodes in the unvisited set (U), all of which are added to the next level for BFS. Alternatively, in (b), all nodes in the unvisited set that have at least one edge with a source in the frontier are included in the next level of the BFS. }
  \label{fig:push-pull}
\end{figure}

Direction-optimizing Breadth-First Search \cite{dobfs} is a BFS traversal strategy that can operate in two modes: push and pull. Conventional implementations of BFS follow a push model in which nodes at the next level are selected by iterating through all outgoing edges from the current frontier (see Figure \ref{fig:push}). However, when the frontier is very large, this leads to many wasted edge comparisons because either the target node is already visited or is in the frontier. In such scenarios, it's better to use a pull approach to BFS, where we iterate through all nodes in the unvisited set and try to identify any node with an immediate parent in the frontier (see Figure \ref{fig:pull}). This is faster because the search only needs to find a single parent in the frontier, and given the size of the frontier, this should happen quickly. Because specific scenarios favor one mode over the other, heuristics are used to choose between the two approaches during the BFS process. The current implementation of BFS within LAGraph uses push-pull in a linear algebraic setting \cite{push-pull-graphblas}. We build on this idea and generalize push-pull for einsum expressions in loops, allowing it to be automatically inferred in GLAM. Additionally, we present a sparsity-based heuristic to pick between push and pull modes. Section \ref{sec:results} presents the speedup associated with applying push-pull to BFS, Multi-Source BFS, and Betweenness Centrality.

\subsubsection{Generalizing Push-Pull} 

This optimization can be generalized as a loop-ordering problem. In the case of BFS, push uses a loop ordered $(i,j)$. The $i^{th}$ entry of the frontier finds the nodes of the next level through conjunction with the graph indexed as $G[i,j]$ and $unvisited[j]$. The pull iteration, on the other hand, uses the $(j,i)$ ordering. The nodes in $unvisited[j]$ and the graph are used to identify a parent in $frontier[i]$. In this section, we generalize this idea of loop-ordering to semiring einsum expressions evaluated within loops.

\begin{wrapfigure}[22]{r}{0.55\textwidth}
\vspace{-1em}
  \definecolor{glamKW}{RGB}{0,70,160}      
  \definecolor{glamName}{RGB}{140,20,90}   
  \definecolor{glamAcc}{RGB}{115,70,165}   
  \definecolor{glamTy}{RGB}{115,70,165}    
  \definecolor{glamText}{gray}{0.12}       
  \definecolor{glamGuide}{gray}{0.75}      
  \lstdefinelanguage{GLAM}{
    sensitive=true,
    alsoother={@},  
    morekeywords={function,while,end,return,if,else,for,break,fixpoint},
    morekeywords=[2]{Tensor,size,transpose,arange,outdegree,nnz},
    morekeywords=[3]{where,min,max,first,second,secondi,udiv,splitmix64,xorshift64,
      pow,sqrt,abs,exp,log},
    morekeywords=[4]{Scalar,Dense,SparseList,SparseByteMap,SparseHash,Element},
    emph={BFSWithPushPull},
    literate=
      {@}{{\glamguide}}2
  }
  \lstset{
    language=GLAM,
    basicstyle=\glamcodesize\ttfamily\color{glamText},
    keywordstyle=\color{glamKW}\bfseries,
    keywordstyle=[2]\color{glamAcc},
    keywordstyle=[3]\color{glamAcc},
    keywordstyle=[4]\color{glamTy},
    emphstyle=\color{glamName},
    columns=flexible,
    keepspaces=true,
    aboveskip=0pt,
    belowskip=0pt,
    breaklines=false
  }
  \begin{tcolorbox}[
    colback=gray!4, colframe=glamGuide,
    boxrule=0.4pt, arc=2pt,
    boxsep=0pt, left=10pt, right=10pt, top=8pt, bottom=8pt
  ]
\begin{lstlisting}
function BFSWithPushPull(G, source)
@n[] = size(G,0)
@frontier = Tensor(n)
@unvisited = Tensor(n)
@level = Tensor(n)
@frontier[source[]] = true
@unvisited[i] = true
@G_T[j,i] = G[i,j]
@level_idx[] = 1
@while(nonempty[])
@@level[i] = level[i] | (frontier[i] * level_idx[])
@@unvisited[i] = unvisited[i] and not frontier[i]
@@push_cost[] = max(min(nnz(frontier,0), nnz(G,0)),1)
@@@* max(min(nnz(G,1), nnz(unvisited,0)),1)
@@pull_cost[] = max(min(nnz(G_T,0), nnz(unvisited,0)),1)
@@@* max(min(nnz(frontier,0), nnz(G_T,1)),1)
@@if(push_cost[] <= pull_cost[])
@@@frontier[j] or= frontier[i] and G[i,j] and unvisited[j]
@@else
@@@frontier[j] or= frontier[i] and G_T[j,i] and unvisited[j]
@@end
@@level_idx[] = level_idx[] + 1
@@nonempty[] or= frontier[i]
@end
@return level
end
\end{lstlisting}
  \end{tcolorbox}
  \vspace{-15pt}
  \caption{BFS after the push-pull rewrite.}
  \label{fig:bfs-push-pull}
\end{wrapfigure}

For a semiring einsum expression within a loop, there may exist one concordant loop ordering. Push-Pull is based on the idea that loop-invariant operands of the einsum expression can be transposed outside the loop, thus allowing the loop to access the tensor in its transposed format. This opens up the possibility of multiple concordant loop orderings. Prior work \cite{autoschedule-taco} has shown that it is possible to reduce the search space of possible loop orderings by eliminating asymptotically worse orderings. In this work, we identify eligible loop orderings and use a cost model to choose among loop orders at runtime.

\subsubsection{Push-Pull Rewrite} 

The rewrite to introduce push-pull starts by analyzing loops in semiring einsum expressions that have at least one loop-independent variable. All loops that contain such a statement are rewritten to include an alternate version of the statement using a transpose of the loop-invariant tensors. When running GLAM programs, users can pass in transposed variants of the input, and they are reused without recomputing the transpose. If a transpose is not provided, the transpose is computed at runtime ahead of processing the loop. Figure \ref{fig:bfs-push-pull} is an example of the push-pull rewrite applied to BFS. The only einsum statement in a loop with multiple orderings is the calculation of the frontier, which is split into two possible orderings: one using loop-invariant $G$ and the other using its transpose $G^T$. The selection heuristic determines the cost of the push and pull iterations and picks between them.

\subsubsection{Push-Pull Selection Heuristic} 

To choose between loop orderings, GLAM uses a cost model to estimate the cost of each ordering. Let $U_i$ represent the set of tensors that are indexed by $i$ and have fill $\hat{1}$. Let $N_i$ represent the set of tensors that are indexed by $i$ and have fill $\hat{0}$. Let $nnz_i(T)$ be the number of non-fill values in the $i^{th}$ level of the tensor $T$ and $S_i$ be the total size of the dimension indexed by $i$. Then the cost of loop ordering $L$ is

\[\mathbb{C}(L) = \prod_{i \in L}\min\Big(\textstyle\sum\limits_{T \in U_i} nnz_i(T) + \min\limits_{R \in N_i} nnz_i(R),\ S_i\Big)\]

For semiring einsum expressions, tensors with fill $\hat{0}$ are conjunctive since they annihilate $\otimes$. In contrast, tensors with fill $\hat{1}$ are disjunctive since it is the identity for $\otimes$. The cost model is an upper bound on the actual runtime cost; for conjunctive operands, the cost is at most the cost of the operand with the fewest non-fill values, whereas for disjunctive operands the cost is at most the sum of non-fills across all disjunctive operands. The number of non-fill values at the $i^{th}$ dimension of a tensor is obtained by assuming that non-fills are uniformly distributed. Using this approach, finding the non-fill count per dimension for sparse tensors is easy. For dense tensors, this is slightly more challenging. For the last index in the loop ordering, assuming the cost of the dense operand is the size of its dimension is appropriate, since all elements at that dimension are expected to be visited in the iteration. However, for all earlier indices, the non-fill count of the dense operands plays an important role in deciding how many slices are processed by subsequent indices. Hence, using the dimension size in such cases can overstate the cost. To get a more accurate cost while keeping computation cheap, we count non-fill values for a subset of dense tensors where non-fill counting is easy. Any tensor with injective write access (i.e., each element of the tensor is written to only once in its loop) is easy to count since, before each write, it can be verified whether the value being written is a non-fill; if so, the associated non-fill counter for the tensor is incremented. The non-fill counts for dense tensors can then be used for more accurate costs. With the approach detailed above, runtime cost computation is very cheap. Section \ref{sec:results} shows that, with this cost model, it's possible to achieve push-pull optimization with comparable performance to heavily performance-engineered kernels like LAGraph's push-pull for BFS.
\subsection{$\Delta$-stepping Optimization}
\label{sec:delta-step}

\begin{figure}[t]
  \centering
  \begin{subfigure}[t]{0.4\linewidth}
    \centering
    \includegraphics[width=\linewidth]{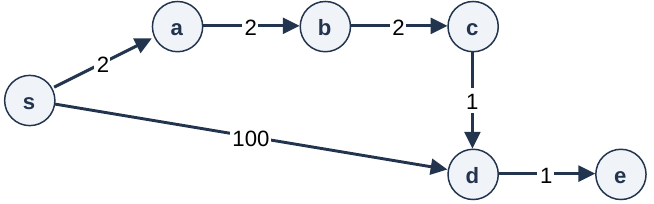}
    \label{fig:sssp-graph}
  \end{subfigure}

  \vspace{0.5em}
  \begin{subfigure}[t]{0.31\linewidth}
    \centering
    \includegraphics[width=\linewidth]{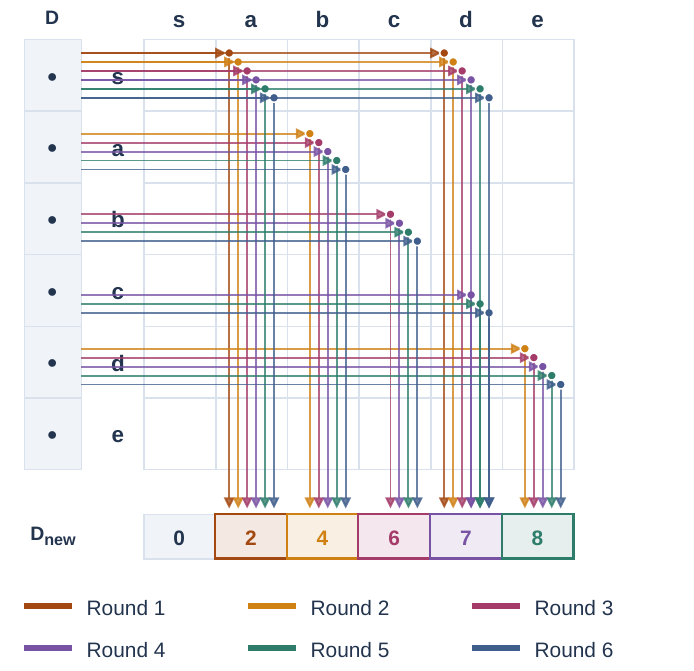}
    \caption{Bellman-Ford}
    \label{fig:ordinary-fixpoint}
  \end{subfigure}\hfill
  \begin{subfigure}[t]{0.31\linewidth}
    \centering
    \includegraphics[width=\linewidth]{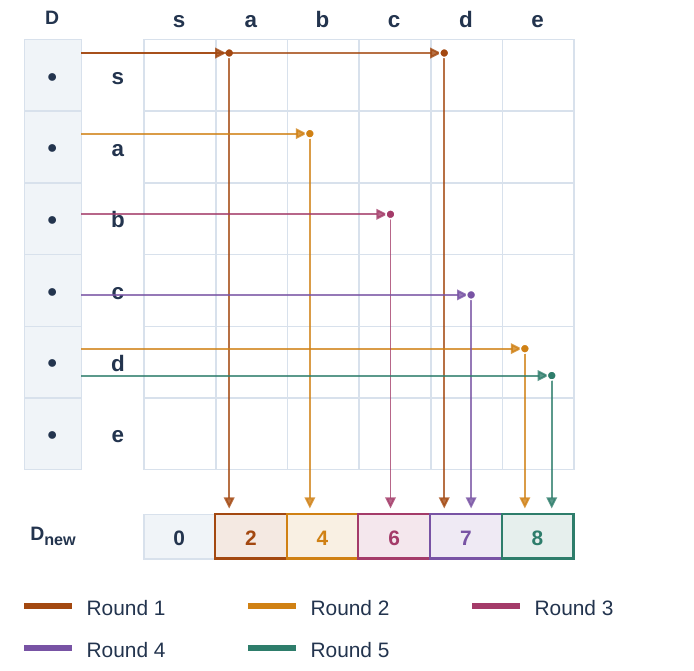}
    \caption{Bellman-Ford with active sets}
    \label{fig:active-fixpoint}
  \end{subfigure}\hfill
  \begin{subfigure}[t]{0.31\linewidth}
    \centering
    \includegraphics[width=\linewidth]{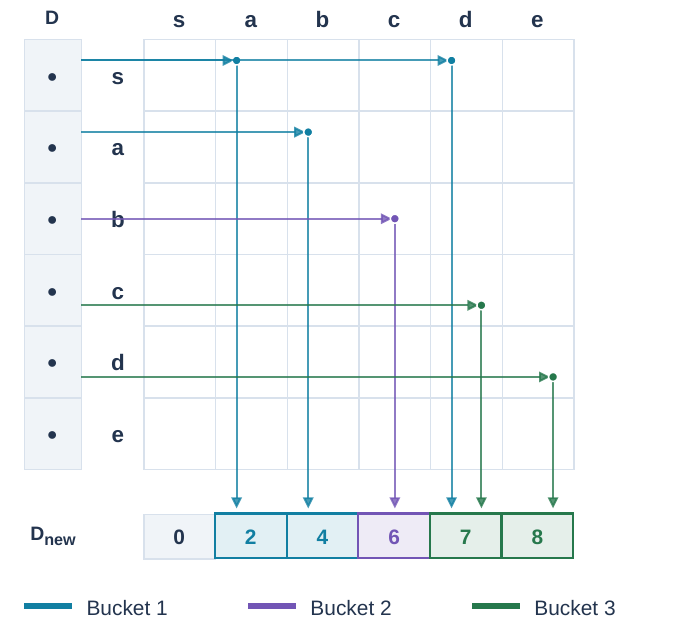}
    \caption{Delta-stepping SSSP ($\Delta = 3$)}
    \label{fig:delta-stepping}
  \end{subfigure}
  \caption{Total edge relaxations on the graph in (a) during Bellman-Ford (29 relaxations), Bellman-Ford with active sets (7 relaxations), and Delta-stepping SSSP (6 relaxations)}
  \label{fig:delta-vs-fixpoint}
\end{figure}

Consider running SSSP on the graph in Figure \ref{fig:delta-vs-fixpoint}, Bellman-Ford would suffer from two types of recomputation: (1) repeated relaxation of edges from inactive nodes and (2) nodes discovered early but updated later trigger recomputation of all the nodes connected to them. Using an active set avoids the first recomputation, but it still suffer from the second. Dijkstra offered an efficient algorithm that avoids the second type of recomputation, but this formulation of SSSP is difficult to represent in linear algebra. Delta-stepping SSSP \cite{delta-step} is a popular alternative to Bellman-Ford. The algorithm offers a middle ground between Dijkstra and Bellman-Ford. The algorithm argues that the computation of the distance vector can be partitioned into buckets. Each bucket $i$ attempts to compute the distances of all nodes that are at distance $d \in [(i)\Delta,(i+1)\Delta)$ from the source. Buckets are processed serially; each bucket's computation starts by masking out nodes outside the current bucket, followed by edge relaxation. This repeats until the bucket is emptied. Each local bucket evaluation follows Bellman-Ford-style edge relaxation while the bucket ordering mirrors the priority queue from Dijkstra's algorithm. Existing research has considered Delta-stepping solely in the context of SSSP; here we show that Delta-stepping SSSP is a specific case of the $\Delta$-stepping optimization. This generalization lets us introduce a compiler pass that allows new algorithms to benefit from $\Delta$-stepping.

\subsubsection{Generalizing $\Delta$-stepping} We start by distinguishing between general fixed points and a subset of fixed points known as stratified fixed points.

\begin{definition}[Fixed points]
    For a function $F$ and input $x$, if there exists $k_1 \in \mathbb{N}$ such that $F^{k_2}(x)=F^{k_1}(x)$ for every $k_2>k_1$, then $F$ has a fixed point on input $x$ denoted by $F^{*}(x)=F^{k_1}(x)$.
\end{definition}

\begin{definition}[Stratified fixed points]

The fixed point of $F$ for input tensor $A$ is said to be stratified if elements of the result $F^{*}(A)$ can be partitioned into groups $G_1,G_2,\dots,G_n$ such that the final fixed-point value of elements in $G_i$ only depend on $G_k \text{ where } k \in \{1,2,\dots,i\}$

\label{def:strat-fixed-point}
\end{definition}

A stratified fixed point is a fixed point in which tensor elements converge at different rates. The elements can be partitioned into groups so that each group depends on earlier groups, but not on later ones. Consequently, the groups reach their fixed points in sequence, i.e. earlier groups reach a fixed point before later groups. 

Stratification of fixed points allows for incremental evaluation: first fixed point for elements in $G_1$ are computed, then the fixed point for elements in $G_2$ and so on until fixed points have been computed for all groups; which gives the final value of $F^{*}(A)$. This process resembles semi-naive evaluation in Datalog \cite{semi-naive-eval,datalog} where, as new facts are added, only the resulting new relations are inferred, rather than recomputing previously derived relations. Incremental evaluation of a stratified fixed point in this way is significantly more efficient than computing a single large fixed-point result. Theorem \ref{thm:decompose-stratified} establishes conditions under which semiring einsum expressions being evaluated to a fixed point can be stratified. 

\begin{theorem}[Decomposing to Stratified fixed points]
Fixed point computations of in-place semiring einsums of the form $A = A \oplus \bigl(\oplus_R \bigl(A \otimes B \bigr)\bigr)$, can be stratified if one of $\oplus$ and $(x \otimes B)$ is \textbf{intensive} (i.e. $\oplus(x) \leq x\ \forall x$) while the other is \textbf{extensive} (i.e. $x \leq x \otimes B\ \forall x$).
\label{thm:decompose-stratified}
\end{theorem}

\begin{proof}
    Consider the case where $\oplus$ is intensive and $(x \otimes B)$ is extensive (the other case follows by symmetry). $\oplus(A)$ is a reduction across all dimensions of $A$ using the $\oplus$ operator. The properties of the operator imply that $\oplus(A)\leq A \leq A\otimes B$. Let $s = \oplus(A)$ and let $h$ satisfy $s < h$. If the einsum expression is run to a fixed point, values in the range $[s,h)$ cannot depend on values greater than or equal to $h$; otherwise, $(x\otimes B)$ could increase their value, contradicting the fixed point condition. Thus, $[s,h)$ forms the first stratum, or level, of the fixed point. The next level, $[h,k)$, is obtained by choosing $k>h$. This process can be repeated until the maximum value of the fixed point is reached. Hence, for a fixed level size $\Delta$, the fixed point can be stratified with levels starting from $s$ and ending at the maximum value of the fixed point.
    
\end{proof}

\begin{wrapfigure}[26]{r}{0.50\textwidth}
\vspace{-1.5em}
  \definecolor{glamKW}{RGB}{0,70,160}      
  \definecolor{glamName}{RGB}{140,20,90}   
  \definecolor{glamAcc}{RGB}{115,70,165}   
  \definecolor{glamTy}{RGB}{115,70,165}    
  \definecolor{glamText}{gray}{0.12}       
  \definecolor{glamGuide}{gray}{0.75}      
  \lstdefinelanguage{GLAM}{
    sensitive=true,
    alsoother={@},  
    morekeywords={function,while,end,return,if,else,for,break,fixpoint},
    morekeywords=[2]{Tensor,size,transpose,arange,outdegree,nnz},
    morekeywords=[3]{where,min,max,first,second,secondi,udiv,splitmix64,xorshift64,
      pow,sqrt,abs,exp,log},
    morekeywords=[4]{Scalar,Dense,SparseList,SparseByteMap,SparseHash,Element},
    emph={BellmanFordWithDeltaStep},
    literate=
      {@}{{\glamguide}}2
  }
  \lstset{
    language=GLAM,
    basicstyle=\glamcodesize\ttfamily\color{glamText},
    keywordstyle=\color{glamKW}\bfseries,
    keywordstyle=[2]\color{glamAcc},
    keywordstyle=[3]\color{glamAcc},
    keywordstyle=[4]\color{glamTy},
    emphstyle=\color{glamName},
    columns=flexible,
    keepspaces=true,
    aboveskip=0pt,
    belowskip=0pt,
    breaklines=false
  }
  \begin{tcolorbox}[
    colback=gray!4, colframe=glamGuide,
    boxrule=0.4pt, arc=2pt,
    boxsep=0pt, left=10pt, right=10pt, top=8pt, bottom=8pt
  ]
\begin{lstlisting}
function BellmanFordWithDeltaStep(G, source)
@n[] = size(G,0)
@D = Tensor(n), D_new = Tensor(n)
@D[source[]] = 0.0
@can_delta_step[] and= G[i,j] >= 0
@if(can_delta_step[])
@@delta[] = 2.0
@@start[] min= D[i]
@@stratum[] = 0, remaining[] = 1
@@while(remaining[] > 0)
@@@lo[] = start[] + stratum[] * delta[]
@@@hi[] = start[] + (stratum[] + 1) * delta[]
@@@X = Tensor(n)
@@@X_new = Tensor(n)
@@@X[i] = D[i]
@@@fixpoint(X)
@@@@X_new[j] min= G[i,j] +
@@@@@where(lo[] <= X[i] < hi[], X[i], Inf)
@@@@X[i] min= X_new[i]
@@@end
@@@D[i] = X[i]
@@@stratum[] += 1
@@@remaining[] += (D[i] >= start[] + stratum[] * delta[])
@@@@and (D[i] != Inf)
@@end
@else
@@... (non delta-stepping code path)
@end
@return D
end
\end{lstlisting}
  \end{tcolorbox}
  \vspace{-15pt}
  \caption{Bellman-Ford after the $\Delta$-stepping rewrite.}
  \label{fig:bf-delta-step}
\end{wrapfigure}

\subsubsection{$\Delta$-stepping rewrite} Theorem \ref{thm:decompose-stratified} defines the conditions under which semiring einsum expressions evaluated to a fixed point can be stratified. Since GLAM supports fixed point loops as a language construct, it's easy to identify occurrences that can be optimized. The challenge is determining whether $(x \otimes B)$ is intensive or extensive, since in many cases this depends not just on the operator but also on the nature of $B$, which cannot be determined at compile time. GLAM addresses this by using a Z3 solver \cite{z3-solver} to materialize a precondition on $B$ (if any) under which $\otimes$ is intensive or extensive. This information is then used to perform a runtime check and conditionally dispatch to a $\Delta$-stepping fixed point evaluation of the einsum.

All eligible fixed point loops can be stratified into levels, with each level computing a fixed point with results up to $\Delta$ more/less than the previous level. The $\Delta$-stepping rewrite is simply this process of breaking up the computation into levels. Figure \ref{fig:bf-delta-step} presents the rewritten GLAM program after applying the $\Delta$-stepping transformation on the Bellman-Ford program in Figure \ref{fig:glam-sample}. The fixed point computation on $D$ is broken into stratified fixed point computation on $X$. For SSSP with the $(\text{min},+)$ semiring, the precondition inferred for $\Delta$-stepping to be eligible is that $G$ must be positive. This precondition is checked first before deciding whether to take the $\Delta$-stepping code path or not. The  $\Delta$-stepping code path matches the structure of the Delta-stepping version of SSSP.

Users must specify the value of $\Delta$ in the schedule if $\Delta$-stepping optimization is applied. The chosen value of $\Delta$ may expose an opportunity to move some computation out of the level-fixpoint loop. During a level's fixed-point computation, a value may fall outside that level; each iteration resets it to $\hat{0}$ until the final iteration, when the value is retained. Rather than repeatedly resetting and recomputing such values, code sinking computes them once outside the loop. This accounts for a level's effects on subsequent levels and depends on the loop-invariant $B$ and on $\Delta$. The solver is again used to identify the condition between elements of $B$ and $\Delta$ for code sinking. In SSSP, the condition is that if an edge weight is greater than $\Delta$, it's a candidate for code sinking. This achieves the same effect as Delta-stepping SSSP, separating the graph's edges into light and heavy edges.

If $\oplus$ is idempotent, the active-set rewrite can be applied after the $\Delta$-stepping rewrite to introduce active sets in the fixpoint loop for $X$.  Since SSSP uses the $(\text{min},+)$ semiring, both optimizations can be applied together. This illustrates an example of rewrites being composed together. Section \ref{sec:results} shows that combining the $\Delta$-stepping and active-set rewrites yields substantial performance gains across multiple benchmarks.

\section{GLAM Compiler}

The GLAM compiler includes a Lark parser that converts a program string into GLAM IR.  The user-specified optimization schedule is applied to this IR. In addition to the three novel optimizations presented in this paper, the compiler also performs common optimizations such as copy propagation, loop-invariant code motion, and dead-code elimination. The straight-line einsum statements in the GLAM IR are then ahead-of-time compiled to sparse tensor kernels by lowering them to an input for the sparse tensor compiler. In the current implementation, GLAM translates these statements into Finch notation for compilation by Finch, though other sparse tensor compilers can also serve as backends. Fixpoint loops are lowered to while loops which terminate when the live inputs to the loop are unchanged. GLAM then lowers the control flow to equivalent Julia statements which dispatch to compiled sparse tensor kernels within their body. 

Programs compiled with the GLAM compiler contain a runtime that supports (1) buffer reuse and (2) buffer format swapping to improve performance further.

\textbf{Buffer Reuse.} To avoid data dependencies, an einsum expression's result has to be written to a buffer separate from its input buffers. No separate buffer is needed when the left- and right-hand side tensors of an einsum expression do not overlap. However, if they do, the result must be written to a scratch buffer and then copied back to the original buffer. The copy-back introduced in this situation can incur large overhead. A more optimized approach is to update the result tensor's reference to point to the scratch buffer and free the previous buffer. For einsum expressions executed in a loop, such as in Bellman-Ford (Figure \ref{fig:bf-active-sets}) where $D$ is updated, the implementation detailed above would allocate a new buffer for $D$ and mark the old one for garbage collection. Despite improved performance from the copy-back approach, this still incurs large overhead due to repeated allocation and deallocation, especially in loops that run over multiple iterations. To overcome this issue, GLAM-compiled code includes a runtime that maintains a pool of buffers; when buffers are released, such as during a $D$ update in Bellman-Ford, they go back into the pool, allowing the buffer to be reused in the next iteration without reallocation. This allows the functions to allocate only on the first iteration of a loop; it then uses the freed buffer from the $(t-1)^{th}$ iteration as the result buffer for the $t^{th}$ iteration. Additionally, liveness analysis frees tensors that are dead after a point so their buffers return to the free pool for reallocation.

\textbf{Buffer Format Swap.} GLAM supports swapping between dense and sparse buffer formats at runtime. This capability is limited to one- and two-dimensional tensors, which cover most tensors used in graph analytics kernels. The user can configure the tensor density below which a sparse buffer can be used. When writing to a tensor with a swappable buffer, GLAM first estimates the output sparsity from the input operands' non-fill counts and chooses which buffer to write to. After the write, GLAM verifies the actual sparsity of the result and can switch if the estimate was incorrect.

\section{Results}
\label{sec:results}

GLAM is evaluated on common graph analytics kernels across a wide array of graph inputs \cite{orkut,livejournal,roadnet-ca,rmat,msdoor,usa-cal-lks} with varying properties. GLAM is compared against LAGraph \cite{lagraph2019} and NetworkX \cite{networkx}. All evaluations are run on a single core of a 24-core Intel Xeon Gold 6226 processor with 192GB of memory. Through the evaluation section, we aim to answer three questions.

\begin{enumerate}[label=\textbf{RQ\arabic*:} , leftmargin=4em]
    \item Can generalized optimizations improve the performance of unoptimized code?
    \item Can generalized optimizations apply across algorithms?
    \item Can multiple optimizations be composed together?
\end{enumerate}

\vspace{1em}

Table \ref{tab:loc-speedup} shows a 5.5$\times$ reduction in geometric mean code size for GLAM programs over LAGraph while maintaining competitive performance. Through the results in the upcoming section, we show that GLAM’s generalized optimization achieves large gains over an unoptimized program (RQ1). Additionally, we show that the push-pull generalization extends beyond BFS to Betweenness Centrality, and the $\Delta$-stepping optimization extends to MSSP (RQ2). For SSSP and MSSP, $\Delta$-stepping and active-set optimizations combine to provide large performance gains (RQ3).

\begin{table}[H]
  \centering
  \caption{Lines of code and geometric-mean speedup per framework. Lines of code are counted using the \texttt{cloc} tool, which is set to ignore blank lines and comments. Speedups are reported with unoptimized GLAM program execution times as the baseline. NetworkX does not provide methods for MSBFS and MSSP.}
  \label{tab:loc-speedup}
  \begin{tabular}{l rr rr rr}
    \toprule
    & \multicolumn{2}{c}{LAGraph} & \multicolumn{2}{c}{NetworkX} & \multicolumn{2}{c}{GLAM with opt} \\
    \cmidrule(lr){2-3} \cmidrule(lr){4-5} \cmidrule(lr){6-7}
    Algorithm & LoC & Speedup & LoC & Speedup & LoC & Speedup \\
    \midrule
    BFS                       & 203 & 1.41$\times$ & 18 & 0.34$\times$ & 26 & 1.2$\times$ \\
    Multi-source BFS          & 123 & 0.81$\times$ & -- & --           & 28 & 1.16$\times$ \\
    SSSP (unweighted)         &  75 & 5.2$\times$ & 107 & 10.2$\times$ & 17 & 5.95$\times$ \\
    SSSP (weighted)     & 251 & 12.8$\times$ & 107 & 1.16$\times$      & 17 & 4.81$\times$ \\
     Multi-source Shortest Path (unweighted)     &  84 & 5.83$\times$ & -- & -- & 18 & 6$\times$ \\
     Multi-source Shortest Path (weighted) &  84 & 2.24$\times$           & -- & -- & 18 & $\infty^{\dagger}$ \\
     Betweenness centrality    & 135 & 1.52$\times$ & 113 & 0.12$\times$ & 49 & 1.1$\times$ \\
    \bottomrule
  \end{tabular}

  \vspace{2pt}
  {\footnotesize $^{\dagger}$GLAM (with optimizations) was the only framework to complete on USA-road-d.CAL and USA-road-d.LKS.}
\end{table}

\label{sec:results}

\subsection{Breadth-First Search (BFS)}

BFS ~\cite{1614191} is a common graph algorithm used to explore graphs, starting from a specified source vertex. In this evaluation, we consider a BFS kernel that is required to return the number of hops from the given source vertex to each node. Figure \ref{fig:bfs-speedup} compares the performance of LAGraph, NetworkX, and optimized GLAM against a baseline implementation of BFS with no optimizations. The evaluation timed each framework by computing the average time spent computing levels from 64 sources, with a one-source warmup and a timeout configured at 15 minutes per graph. The LAGraph kernel uses the push-pull optimization, while GLAM automatically infers that the push-pull optimization can be applied. On com-Orkut \cite{orkut} and soc-LiveJournal1 \cite{livejournal} graphs, GLAM's generalized push-pull achieves performance similar to that of the heavily performance-engineered push-pull kernel used by LAGraph. On the rmat:22:64 \cite{rmat} graph, LAGraph outperforms GLAM significantly. This is because the heuristic used in the generalized push-pull implementation assumes a uniform distribution of edges across nodes, whereas RMAT is a heavily skewed graph with a small subset of vertices having a high degree. This leads the heuristic to pick push since the frontier is small, but because these nodes have such high degree, pull would have been a more profitable choice. However, this gap can be bridged by using a better heuristic that accounts for edge distribution at runtime. On sc-msdoor \cite{msdoor}  and road networks \cite{roadnet-ca,usa-cal-lks}, the push-pull optimization yields no performance gain since kernels mostly push. However, the plot shows that unoptimized GLAM outperforms LAGraph on sc-msdoor, while LAGraph outperforms unoptimized GLAM on road networks. This discrepancy stems purely from differences in backend implementation between the two frameworks and is not due to the push-pull optimization. The NetworkX implementation here uses the GraphBLAS backend but with a push-only kernel. Because it uses a push-only kernel, its performance is closer to that of the unoptimized program. NetworkX performs much worse than the unoptimized program on road networks because it pays a fixed Python overhead for each level processed, and since many levels are processed for high-diameter graphs, that compounds.


\definecolor{ink}{HTML}{1F1F1E}
\definecolor{inkmuted}{HTML}{5C5C5A}
\definecolor{gridc}{HTML}{E4E3DF}
\definecolor{cLagraph}{HTML}{44AA99}
\definecolor{cNetworkx}{HTML}{CC6677}
\definecolor{cGlamNoopt}{HTML}{DDCC77}
\definecolor{cGlamOpt}{HTML}{332288}

\begin{figure}[H]
\centering
\begin{tikzpicture}
\begin{axis}[
  width=\textwidth, height=7cm,
  ymode=log, log basis y=2, log origin y=0,
  ymin=0.015625, ymax=32,
  xmin=-0.5, xmax=6.5,
  xtick={0,1,2,3,4,5,6},
  xticklabels={com-Orkut,soc-LiveJournal1,rmat:22:64,sc-msdoor,roadNet-CA,USA-road-d.CAL,USA-road-d.LKS},
  xticklabel style={font=\footnotesize, text=black, rotate=25, anchor=north east, inner sep=1pt},
  ytick={0.015625,0.0625,0.25,1,4,16},
  yticklabels={$1/64\times$,$1/16\times$,$1/4\times$,$1\times$,$4\times$,$16\times$},
  yticklabel style={font=\small, text=black},
  minor ytick={}, tick style={draw=none},
  ymajorgrids, major grid style={gridc, line width=0.5pt},
  axis x line*=bottom, axis y line*=left, x axis line style={inkmuted, -},
  y axis line style={draw=none},
  ylabel={Speedup (log scale)},
  ylabel style={text=black, font=\footnotesize},
  legend style={at={(0.5,-0.24)}, anchor=north, draw=none, fill=none,
    font=\small, column sep=6pt},
  legend columns=2,
  legend cell align=left,
  clip=false,
]
\addlegendimage{ink, dashed, line width=0.9pt}
\addlegendentry{GLAM (no optimization) ($1\times$)}
\addplot[ybar, bar width=0.1820, bar shift=0pt, area legend, draw=none, fill=cLagraph] coordinates {(-0.2333,3.71684) (0.7667,1.35756) (1.7667,7.15737) (2.7667,0.221783) (3.7667,0.907664) (4.7667,1.21239) (5.7667,1.25756)};
\addlegendentry{LAGraph}
\addplot[ybar, bar width=0.1820, bar shift=0pt, area legend, draw=none, fill=cNetworkx] coordinates {(0.0000,0.877135) (1.0000,0.384273) (2.0000,0.765418) (3.0000,0.166536) (4.0000,0.24737) (5.0000,0.233661) (6.0000,0.222799)};
\addlegendentry{NetworkX (GraphBLAS backend)}
\addplot[ybar, bar width=0.1820, bar shift=0pt, area legend, draw=none, fill=cGlamOpt] coordinates {(0.2333,2.30477) (1.2333,1.26785) (2.2333,1.42804) (3.2333,0.982403) (4.2333,0.973622) (5.2333,0.956495) (6.2333,0.948161)};
\addlegendentry{GLAM (push-pull)}
\draw[ink, dashed, line width=0.9pt] (axis cs:-0.5,1) -- (axis cs:6.5,1);
\node[anchor=west, rotate=90, font=\tiny] at (axis cs:-0.2333,3.93985) {$3.7\times$};
\node[anchor=west, rotate=90, font=\tiny] at (axis cs:0.7667,1.43901) {$1.4\times$};
\node[anchor=west, rotate=90, font=\tiny] at (axis cs:1.7667,7.58682) {$7.2\times$};
\node[anchor=east, rotate=90, font=\tiny] at (axis cs:2.7667,0.209229) {$0.22\times$};
\node[anchor=east, rotate=90, font=\tiny] at (axis cs:3.7667,0.856287) {$0.91\times$};
\node[anchor=west, rotate=90, font=\tiny] at (axis cs:4.7667,1.28513) {$1.2\times$};
\node[anchor=west, rotate=90, font=\tiny] at (axis cs:5.7667,1.33301) {$1.3\times$};
\node[anchor=east, rotate=90, font=\tiny] at (axis cs:0.0000,0.827486) {$0.88\times$};
\node[anchor=east, rotate=90, font=\tiny] at (axis cs:1.0000,0.362521) {$0.38\times$};
\node[anchor=east, rotate=90, font=\tiny] at (axis cs:2.0000,0.722093) {$0.77\times$};
\node[anchor=east, rotate=90, font=\tiny] at (axis cs:3.0000,0.15711) {$0.17\times$};
\node[anchor=east, rotate=90, font=\tiny] at (axis cs:4.0000,0.233368) {$0.25\times$};
\node[anchor=east, rotate=90, font=\tiny] at (axis cs:5.0000,0.220435) {$0.23\times$};
\node[anchor=east, rotate=90, font=\tiny] at (axis cs:6.0000,0.210188) {$0.22\times$};
\node[anchor=west, rotate=90, font=\tiny] at (axis cs:0.2333,2.44306) {$2.3\times$};
\node[anchor=west, rotate=90, font=\tiny] at (axis cs:1.2333,1.34392) {$1.3\times$};
\node[anchor=west, rotate=90, font=\tiny] at (axis cs:2.2333,1.51372) {$1.4\times$};
\node[anchor=east, rotate=90, font=\tiny] at (axis cs:3.2333,0.926795) {$0.98\times$};
\node[anchor=east, rotate=90, font=\tiny] at (axis cs:4.2333,0.918511) {$0.97\times$};
\node[anchor=east, rotate=90, font=\tiny] at (axis cs:5.2333,0.902353) {$0.96\times$};
\node[anchor=east, rotate=90, font=\tiny] at (axis cs:6.2333,0.894491) {$0.95\times$};
\end{axis}
\end{tikzpicture}
\caption{BFS speedup (higher is better).}
\label{fig:bfs-speedup}
\end{figure}

\subsection{Multi-Source Breadth-First Search (MSBFS)}

MSBFS kernels run the search from multiple sources to identify the hop count of nodes to each source. Figure \ref{fig:multi-src-bfs-speedup} shows the performance of frameworks on this task. The evaluation was done with 10 source vertices, and samples were collected with one warmup and 3 timed runs, with a 15-minute timeout per graph. The LAGraph implementation of MSBFS uses a push-only approach and therefore achieves performance very close to an unoptimized implementation. GLAM, on the other hand, identifies that the push-pull optimization can be applied to MSBFS, as it was to BFS, and achieves performance improvements on com-Orkut \cite{orkut}, soc-LiveJournal1 \cite{livejournal} and RMAT \cite{rmat}. On sc-msdoor \cite{msdoor}  and road networks \cite{roadnet-ca,usa-cal-lks}, push-pull optimizations yield no performance gain since kernels mostly push. However, the plot shows that unoptimized GLAM outperforms LAGraph on sc-msdoor, while LAGraph outperforms unoptimized GLAM on road networks. This discrepancy stems purely from differences in backend implementation between the two frameworks. NetworkX does not provide a method for MSBFS; therefore, it is not included in this comparison.


\definecolor{ink}{HTML}{1F1F1E}
\definecolor{inkmuted}{HTML}{5C5C5A}
\definecolor{gridc}{HTML}{E4E3DF}
\definecolor{cLagraph}{HTML}{44AA99}
\definecolor{cGlamNoopt}{HTML}{DDCC77}
\definecolor{cGlamOpt}{HTML}{332288}

\begin{figure}[H]
\centering
\begin{tikzpicture}
\begin{axis}[
  width=\textwidth, height=7cm,
  ymode=log, log basis y=2, log origin y=0,
  ymin=0.125, ymax=8,
  xmin=-0.5, xmax=6.5,
  xtick={0,1,2,3,4,5,6},
  xticklabels={com-Orkut,soc-LiveJournal1,rmat:22:64,sc-msdoor,roadNet-CA,USA-road-d.CAL,USA-road-d.LKS},
  xticklabel style={font=\footnotesize, text=black, rotate=25, anchor=north east, inner sep=1pt},
  ytick={0.125,0.25,0.5,1,2,4,8},
  yticklabels={$1/8\times$,$1/4\times$,$1/2\times$,$1\times$,$2\times$,$4\times$,$8\times$},
  yticklabel style={font=\small, text=black},
  minor ytick={}, tick style={draw=none},
  ymajorgrids, major grid style={gridc, line width=0.5pt},
  axis x line*=bottom, axis y line*=left, x axis line style={inkmuted, -},
  y axis line style={draw=none},
  ylabel={Speedup (log scale)},
  ylabel style={text=black, font=\footnotesize},
  legend style={at={(0.5,-0.24)}, anchor=north, draw=none, fill=none,
    font=\small, column sep=6pt},
  legend columns=3,
  legend cell align=left,
  clip=false,
]
\addlegendimage{ink, dashed, line width=0.9pt}
\addlegendentry{GLAM (no optimization) ($1\times$)}
\addplot[ybar, bar width=0.2730, bar shift=0pt, area legend, draw=none, fill=cLagraph] coordinates {(-0.1750,1.54583) (0.8250,0.74171) (1.8250,0.87724) (2.8250,0.18266) (3.8250,1.04218) (4.8250,1.11339) (5.8250,1.0555)};
\addlegendentry{LAGraph}
\addplot[ybar, bar width=0.2730, bar shift=0pt, area legend, draw=none, fill=cGlamOpt] coordinates {(0.1750,2.95008) (1.1750,1.2817) (2.1750,1.06103) (3.1750,0.881667) (4.1750,0.956039) (5.1750,0.90177) (6.1750,0.902622)};
\addlegendentry{GLAM (push-pull)}
\draw[ink, dashed, line width=0.9pt] (axis cs:-0.5,1) -- (axis cs:6.5,1);
\node[anchor=south, font=\scriptsize] at (axis cs:-0.1750,1.63858) {$1.5\times$};
\node[anchor=north, font=\scriptsize] at (axis cs:0.8250,0.699727) {$0.74\times$};
\node[anchor=north, font=\scriptsize] at (axis cs:1.8250,0.827585) {$0.88\times$};
\node[anchor=north, font=\scriptsize] at (axis cs:2.8250,0.172321) {$0.18\times$};
\node[anchor=south, font=\scriptsize] at (axis cs:3.8250,1.10471) {$1\times$};
\node[anchor=south, font=\scriptsize] at (axis cs:4.8250,1.18019) {$1.1\times$};
\node[anchor=south, font=\scriptsize] at (axis cs:5.8250,1.11883) {$1.1\times$};
\node[anchor=south, font=\scriptsize] at (axis cs:0.1750,3.12708) {$3\times$};
\node[anchor=south, font=\scriptsize] at (axis cs:1.1750,1.3586) {$1.3\times$};
\node[anchor=south, font=\scriptsize] at (axis cs:2.1750,1.1247) {$1.1\times$};
\node[anchor=north, font=\scriptsize] at (axis cs:3.1750,0.831761) {$0.88\times$};
\node[anchor=north, font=\scriptsize] at (axis cs:4.1750,0.901924) {$0.96\times$};
\node[anchor=north, font=\scriptsize] at (axis cs:5.1750,0.850727) {$0.9\times$};
\node[anchor=north, font=\scriptsize] at (axis cs:6.1750,0.851531) {$0.9\times$};
\end{axis}
\end{tikzpicture}
\caption{Multi-source BFS speedup (higher is better).}
\label{fig:multi-src-bfs-speedup}
\end{figure}

\subsection{Single-Source Shortest Path (SSSP)}

SSSP computes shortest paths from a source vertex to every reachable vertex. Figure \ref{fig:sssp-speedup} compares framework performance on SSSP kernels. Each evaluation computes distances from the same source, with one warmup run and five timed runs; each graph has a 15-minute timeout, and any framework that runs at least one timed run is reported. Unlike BFS, SSSP depends on edge weights. The com-Orkut \cite{orkut}, soc-LiveJournal1 \cite{livejournal}, and roadNet-CA \cite{roadnet-ca} graphs have unit weights. The USA-CAL and USA-LKS road networks \cite{usa-cal-lks} use edge weights to represent distances, while RMAT \cite{rmat} and sc-msdoor \cite{msdoor} have uniformly distributed positive weights. For delta-stepping SSSP in LAGraph and $\Delta$-stepping optimization in GLAM the unweighted graphs used $\Delta = 2$, USA-CAL and USA-LKS used $\Delta = 50000$, sc-msdoor used $\Delta = 16$ and RMAT used $\Delta = 0.05$.

For LAGraph, the comparison includes its Bellman–Ford and delta-stepping kernels. NetworkX selects BFS or Bellman-Ford depending on whether the graph is unweighted or weighted. GLAM is evaluated with active-set optimization, $\Delta$-stepping optimization, and both optimizations enabled. On unweighted graphs, LAGraph's Bellman–Ford kernel, GLAM with active sets, and NetworkX perform similarly, and all substantially outperform the unoptimized implementation. On weighted graphs, however, these gains diminish: NetworkX's Bellman-Ford implementation times out on LKS and offers little improvement on CAL, sc-msdoor, and RMAT. LAGraph's $\Delta$-stepping kernel, by contrast, delivers strong speedups. GLAM's $\Delta$-stepping rewrite alone yields little improvement, but combining it with active sets achieves gains comparable to LAGraph's $\Delta$-stepping kernel. A performance gap remains because LAGraph's implementation is specialized and hand-tuned for this kernel, whereas GLAM generates more general code. For instance, GLAM code includes a precondition that verifies all edge weights are positive before entering the $\Delta$-stepping path; LAGraph assumes this condition holds.


\definecolor{ink}{HTML}{1F1F1E}
\definecolor{inkmuted}{HTML}{5C5C5A}
\definecolor{gridc}{HTML}{E4E3DF}
\definecolor{cLagraphActiveSet}{HTML}{44AA99}
\definecolor{cLagraphDeltaStep}{HTML}{999933}
\definecolor{cNetworkx}{HTML}{CC6677}
\definecolor{cGlamNoopt}{HTML}{DDCC77}
\definecolor{cGlamOptActiveSet}{HTML}{117733}
\definecolor{cGlamOpt}{HTML}{332288}
\definecolor{cGlamOptDeltaStepActiveSet}{HTML}{882255}

\begin{figure}[H]
\centering
\begin{tikzpicture}
\begin{axis}[
  width=\textwidth, height=7cm,
  ymode=log, log basis y=2, log origin y=0,
  ymin=0.0625, ymax=256,
  xmin=-0.5, xmax=6.5,
  xtick={0,1,2,3,4,5,6},
  xticklabels={com-Orkut,soc-LiveJournal1,rmat:22:64,sc-msdoor,roadNet-CA,USA-road-d.CAL,USA-road-d.LKS},
  xticklabel style={font=\footnotesize, text=black, rotate=25, anchor=north east, inner sep=1pt},
  ytick={0.0625,0.25,1,4,16,64,256},
  yticklabels={$1/16\times$,$1/4\times$,$1\times$,$4\times$,$16\times$,$64\times$,$256\times$},
  yticklabel style={font=\small, text=black},
  minor ytick={}, tick style={draw=none},
  ymajorgrids, major grid style={gridc, line width=0.5pt},
  axis x line*=bottom, axis y line*=left, x axis line style={inkmuted, -},
  y axis line style={draw=none},
  ylabel={Speedup (log scale)},
  ylabel style={text=black, font=\footnotesize},
  legend style={at={(0.5,-0.24)}, anchor=north, draw=none, fill=none,
    font=\small, column sep=6pt},
  legend columns=3,
  legend cell align=left,
  clip=false,
]
\addlegendimage{ink, dashed, line width=0.9pt}
\addlegendentry{GLAM (no opt) ($1\times$)}
\addplot[ybar, bar width=0.0910, bar shift=0pt, area legend, draw=none, fill=cLagraphActiveSet] coordinates {(-0.2917,2.08213) (0.7083,3.86442) (1.7083,2.18497) (2.7083,1.59814) (3.7083,17.466) (4.7083,1.56858)};
\addlegendentry{LAGraph (Bellman Ford)}
\addplot[ybar, bar width=0.0910, bar shift=0pt, area legend, draw=none, fill=cLagraphDeltaStep] coordinates {(-0.1750,0.809086) (0.8250,1.67342) (1.8250,1.67584) (2.8250,6.50197) (3.8250,5.50695) (4.8250,38.6897) (5.8250,64.6291)};
\addlegendentry{LAGraph (delta-step SSSP)}
\addplot[ybar, bar width=0.0910, bar shift=0pt, area legend, draw=none, fill=cNetworkx] coordinates {(-0.0583,5.09175) (0.9417,5.54758) (1.9417,1.92916) (2.9417,0.932444) (3.9417,37.0289) (4.9417,1.00584) (5.9417,0.998546)};
\addlegendentry{NetworkX (GraphBLAS)}
\addplot[ybar, bar width=0.0910, bar shift=0pt, area legend, draw=none, fill=cGlamOptActiveSet] coordinates {(0.0583,1.51452) (1.0583,3.32489) (2.0583,1.92749) (3.0583,1.56969) (4.0583,41.7351) (5.0583,1.92741) (6.0583,1.84834)};
\addlegendentry{GLAM (active-set)}
\addplot[ybar, bar width=0.0910, bar shift=0pt, area legend, draw=none, fill=cGlamOpt] coordinates {(0.1750,0.564793) (1.1750,0.771673) (2.1750,0.987138) (3.1750,0.962678) (4.1750,0.624289) (5.1750,0.439926)};
\addlegendentry{GLAM ($\Delta$-step)}
\addplot[ybar, bar width=0.0910, bar shift=0pt, area legend, draw=none, fill=cGlamOptDeltaStepActiveSet] coordinates {(0.2917,0.966702) (1.2917,1.43423) (2.2917,1.10289) (3.2917,2.05623) (4.2917,1.4545) (5.2917,12.6207) (6.2917,18.6398)};
\addlegendentry{GLAM ($\Delta$-step, active-set)}
\draw[ink, dashed, line width=0.9pt] (axis cs:-0.5,1) -- (axis cs:6.5,1);
\node[anchor=west, rotate=90, font=\tiny] at (axis cs:-0.2917,2.20706) {$2.1\times$};
\node[anchor=west, rotate=90, font=\tiny] at (axis cs:0.7083,4.09629) {$3.9\times$};
\node[anchor=west, rotate=90, font=\tiny] at (axis cs:1.7083,2.31607) {$2.2\times$};
\node[anchor=west, rotate=90, font=\tiny] at (axis cs:2.7083,1.69403) {$1.6\times$};
\node[anchor=west, rotate=90, font=\tiny] at (axis cs:3.7083,18.5139) {$17\times$};
\node[anchor=west, rotate=90, font=\tiny] at (axis cs:4.7083,1.6627) {$1.6\times$};
\node[anchor=west, rotate=90, font=\tiny, text=inkmuted] at (axis cs:5.7083,1.06) {n/a};
\node[anchor=east, rotate=90, font=\tiny] at (axis cs:-0.1750,0.763289) {$0.81\times$};
\node[anchor=west, rotate=90, font=\tiny] at (axis cs:0.8250,1.77383) {$1.7\times$};
\node[anchor=west, rotate=90, font=\tiny] at (axis cs:1.8250,1.77639) {$1.7\times$};
\node[anchor=west, rotate=90, font=\tiny] at (axis cs:2.8250,6.89209) {$6.5\times$};
\node[anchor=west, rotate=90, font=\tiny] at (axis cs:3.8250,5.83737) {$5.5\times$};
\node[anchor=west, rotate=90, font=\tiny] at (axis cs:4.8250,41.0111) {$39\times$};
\node[anchor=west, rotate=90, font=\tiny] at (axis cs:5.8250,68.5068) {$65\times$};
\node[anchor=west, rotate=90, font=\tiny] at (axis cs:-0.0583,5.39725) {$5.1\times$};
\node[anchor=west, rotate=90, font=\tiny] at (axis cs:0.9417,5.88043) {$5.5\times$};
\node[anchor=west, rotate=90, font=\tiny] at (axis cs:1.9417,2.04491) {$1.9\times$};
\node[anchor=east, rotate=90, font=\tiny] at (axis cs:2.9417,0.879664) {$0.93\times$};
\node[anchor=west, rotate=90, font=\tiny] at (axis cs:3.9417,39.2507) {$37\times$};
\node[anchor=west, rotate=90, font=\tiny] at (axis cs:4.9417,1.06619) {$1\times$};
\node[anchor=east, rotate=90, font=\tiny] at (axis cs:5.9417,0.942024) {$1\times$};
\node[anchor=west, rotate=90, font=\tiny] at (axis cs:0.0583,1.6054) {$1.5\times$};
\node[anchor=west, rotate=90, font=\tiny] at (axis cs:1.0583,3.52438) {$3.3\times$};
\node[anchor=west, rotate=90, font=\tiny] at (axis cs:2.0583,2.04314) {$1.9\times$};
\node[anchor=west, rotate=90, font=\tiny] at (axis cs:3.0583,1.66387) {$1.6\times$};
\node[anchor=west, rotate=90, font=\tiny] at (axis cs:4.0583,44.2392) {$42\times$};
\node[anchor=west, rotate=90, font=\tiny] at (axis cs:5.0583,2.04305) {$1.9\times$};
\node[anchor=west, rotate=90, font=\tiny] at (axis cs:6.0583,1.95924) {$1.8\times$};
\node[anchor=east, rotate=90, font=\tiny] at (axis cs:0.1750,0.532823) {$0.56\times$};
\node[anchor=east, rotate=90, font=\tiny] at (axis cs:1.1750,0.727993) {$0.77\times$};
\node[anchor=east, rotate=90, font=\tiny] at (axis cs:2.1750,0.931262) {$0.99\times$};
\node[anchor=east, rotate=90, font=\tiny] at (axis cs:3.1750,0.908187) {$0.96\times$};
\node[anchor=east, rotate=90, font=\tiny] at (axis cs:4.1750,0.588951) {$0.62\times$};
\node[anchor=east, rotate=90, font=\tiny] at (axis cs:5.1750,0.415025) {$0.44\times$};
\node[anchor=west, rotate=90, font=\tiny, text=inkmuted] at (axis cs:6.1750,1.06) {n/a};
\node[anchor=east, rotate=90, font=\tiny] at (axis cs:0.2917,0.911983) {$0.97\times$};
\node[anchor=west, rotate=90, font=\tiny] at (axis cs:1.2917,1.52029) {$1.4\times$};
\node[anchor=west, rotate=90, font=\tiny] at (axis cs:2.2917,1.16907) {$1.1\times$};
\node[anchor=west, rotate=90, font=\tiny] at (axis cs:3.2917,2.1796) {$2.1\times$};
\node[anchor=west, rotate=90, font=\tiny] at (axis cs:4.2917,1.54177) {$1.5\times$};
\node[anchor=west, rotate=90, font=\tiny] at (axis cs:5.2917,13.378) {$13\times$};
\node[anchor=west, rotate=90, font=\tiny] at (axis cs:6.2917,19.7582) {$19\times$};
\end{axis}
\end{tikzpicture}
\caption{SSSP speedup (higher is better).}
\label{fig:sssp-speedup}
\end{figure}

\subsection{Multi-Source Shortest Path (MSSP)}


\definecolor{ink}{HTML}{1F1F1E}
\definecolor{inkmuted}{HTML}{5C5C5A}
\definecolor{gridc}{HTML}{E4E3DF}
\definecolor{cLagraphActiveSet}{HTML}{44AA99}
\definecolor{cGlamNoopt}{HTML}{DDCC77}
\definecolor{cGlamOptActiveSet}{HTML}{117733}
\definecolor{cGlamOpt}{HTML}{332288}
\definecolor{cGlamOptDeltaStepActiveSet}{HTML}{882255}

\begin{figure}[H]
\centering
\begin{tikzpicture}
\begin{axis}[
  width=\textwidth, height=6cm,
  ymode=log, log basis y=2, log origin y=0,
  ymin=0.0625, ymax=128,
  xmin=-0.5, xmax=6.5,
  xtick={0,1,2,3,4,5,6},
  xticklabels={com-Orkut,soc-LiveJournal1,rmat:22:64,sc-msdoor,roadNet-CA,USA-road-d.CAL,USA-road-d.LKS},
  xticklabel style={font=\footnotesize, text=black, rotate=25, anchor=north east, inner sep=1pt},
  ytick={0.0625,0.25,1,4,16,64},
  yticklabels={$1/16\times$,$1/4\times$,$1\times$,$4\times$,$16\times$,$64\times$},
  yticklabel style={font=\small, text=black},
  minor ytick={}, tick style={draw=none},
  ymajorgrids, major grid style={gridc, line width=0.5pt},
  axis x line*=bottom, axis y line*=left, x axis line style={inkmuted, -},
  y axis line style={draw=none},
  ylabel={Speedup (log scale)},
  ylabel style={text=black, font=\footnotesize},
  legend style={at={(0.5,-0.24)}, anchor=north, draw=none, fill=none,
    font=\small, column sep=6pt},
  legend columns=3,
  legend cell align=left,
  clip=false,
]
\addlegendimage{ink, dashed, line width=0.9pt}
\addlegendentry{GLAM (no opt) ($1\times$)}
\addplot[ybar, bar width=0.1365, bar shift=0pt, area legend, draw=none, fill=cLagraphActiveSet] coordinates {(-0.2625,2.16536) (0.7375,4.05828) (1.7375,2.41771) (2.7375,2.0729) (3.7375,22.5252)};
\addlegendentry{LAGraph}
\addplot[ybar, bar width=0.1365, bar shift=0pt, area legend, draw=none, fill=cGlamOptActiveSet] coordinates {(-0.0875,1.72655) (0.9125,3.11985) (1.9125,1.9158) (2.9125,1.37031) (3.9125,40.0387)};
\addlegendentry{GLAM (active-set)}
\addplot[ybar, bar width=0.1365, bar shift=0pt, area legend, draw=none, fill=cGlamOpt] coordinates {(0.0875,0.582326) (1.0875,0.808329) (2.0875,1.10918) (3.0875,1.08891) (4.0875,0.692701)};
\addlegendentry{GLAM ($\Delta$-step)}
\addplot[ybar, bar width=0.1365, bar shift=0pt, area legend, draw=none, fill=cGlamOptDeltaStepActiveSet] coordinates {(0.2625,1.27921) (1.2625,1.65358) (2.2625,1.28953) (3.2625,2.81734) (4.2625,1.59726) (5.2625,64) (6.2625,64)};
\addlegendentry{GLAM ($\Delta$-step, active-set)}
\draw[ink, dashed, line width=0.9pt] (axis cs:-0.5,1) -- (axis cs:6.5,1);
\node[anchor=west, rotate=90, font=\tiny] at (axis cs:-0.2625,2.29528) {$2.2\times$};
\node[anchor=west, rotate=90, font=\tiny] at (axis cs:0.7375,4.30177) {$4.1\times$};
\node[anchor=west, rotate=90, font=\tiny] at (axis cs:1.7375,2.56277) {$2.4\times$};
\node[anchor=west, rotate=90, font=\tiny] at (axis cs:2.7375,2.19728) {$2.1\times$};
\node[anchor=west, rotate=90, font=\tiny] at (axis cs:3.7375,23.8768) {$23\times$};
\node[anchor=west, rotate=90, font=\tiny, text=inkmuted] at (axis cs:4.7375,1.06) {n/a};
\node[anchor=west, rotate=90, font=\tiny, text=inkmuted] at (axis cs:5.7375,1.06) {n/a};
\node[anchor=west, rotate=90, font=\tiny] at (axis cs:-0.0875,1.83015) {$1.7\times$};
\node[anchor=west, rotate=90, font=\tiny] at (axis cs:0.9125,3.30704) {$3.1\times$};
\node[anchor=west, rotate=90, font=\tiny] at (axis cs:1.9125,2.03075) {$1.9\times$};
\node[anchor=west, rotate=90, font=\tiny] at (axis cs:2.9125,1.45253) {$1.4\times$};
\node[anchor=west, rotate=90, font=\tiny] at (axis cs:3.9125,42.441) {$40\times$};
\node[anchor=west, rotate=90, font=\tiny, text=inkmuted] at (axis cs:4.9125,1.06) {n/a};
\node[anchor=west, rotate=90, font=\tiny, text=inkmuted] at (axis cs:5.9125,1.06) {n/a};
\node[anchor=east, rotate=90, font=\tiny] at (axis cs:0.0875,0.549364) {$0.58\times$};
\node[anchor=east, rotate=90, font=\tiny] at (axis cs:1.0875,0.762575) {$0.81\times$};
\node[anchor=west, rotate=90, font=\tiny] at (axis cs:2.0875,1.17573) {$1.1\times$};
\node[anchor=west, rotate=90, font=\tiny] at (axis cs:3.0875,1.15424) {$1.1\times$};
\node[anchor=east, rotate=90, font=\tiny] at (axis cs:4.0875,0.653491) {$0.69\times$};
\node[anchor=west, rotate=90, font=\tiny, text=inkmuted] at (axis cs:5.0875,1.06) {n/a};
\node[anchor=west, rotate=90, font=\tiny, text=inkmuted] at (axis cs:6.0875,1.06) {n/a};
\node[anchor=west, rotate=90, font=\tiny] at (axis cs:0.2625,1.35596) {$1.3\times$};
\node[anchor=west, rotate=90, font=\tiny] at (axis cs:1.2625,1.75279) {$1.7\times$};
\node[anchor=west, rotate=90, font=\tiny] at (axis cs:2.2625,1.3669) {$1.3\times$};
\node[anchor=west, rotate=90, font=\tiny] at (axis cs:3.2625,2.98639) {$2.8\times$};
\node[anchor=west, rotate=90, font=\tiny] at (axis cs:4.2625,1.69309) {$1.6\times$};
\node[anchor=south, align=center, font=\tiny] at (axis cs:5.2625,67.84) {$\infty$\\(73.3\,s)};
\node[anchor=south, align=center, font=\tiny] at (axis cs:6.2625,67.84) {$\infty$\\(119\,s)};
\end{axis}
\end{tikzpicture}
\caption{Multi-source SSSP speedup (higher is better).}
\label{fig:multi-src-sssp-speedup}
\end{figure}

MSSP attempts to identify the shortest path from multiple sources to all nodes in the graph. Figure \ref{fig:multi-src-sssp-speedup} compares frameworks for this kernel. The evaluation runs one warmup and two timed runs, with a timeout of 20 minutes per graph. LAGraph does not have a pre-written kernel for MSSP, so we extend LAGraph's Bellman-Ford kernel to run on multiple sources. Similar to the previous result, on unweighted graphs, GLAM's active-set optimization allows the GLAM kernel to be competitive with the LAGraph implementation. For weighted graphs, LAGraph and GLAM's active-set optimized version show limited performance improvements. GLAM's $\Delta$-stepping + active-set optimized version shows significantly stronger performance gains (using same $\Delta$ values as in SSSP). Under the enforced timeout, this was the only variant that completed on the USA-CAL and USA-LKS \cite{usa-cal-lks} input graphs. NetworkX does not provide a method for MSSP; therefore, it is not included in this comparison.

\subsection{Betweenness Centrality (BC)}


\definecolor{ink}{HTML}{1F1F1E}
\definecolor{inkmuted}{HTML}{5C5C5A}
\definecolor{gridc}{HTML}{E4E3DF}
\definecolor{cLagraph}{HTML}{44AA99}
\definecolor{cNetworkx}{HTML}{CC6677}
\definecolor{cGlamNoopt}{HTML}{DDCC77}
\definecolor{cGlamPushPull}{HTML}{332288}

\begin{figure}[H]
\centering
\begin{tikzpicture}
\begin{axis}[
  width=\textwidth, height=7cm,
  ymode=log, log basis y=2, log origin y=0,
  ymin=0.03125, ymax=8,
  xmin=-0.5, xmax=6.5,
  xtick={0,1,2,3,4,5,6},
  xticklabels={com-Orkut,soc-LiveJournal1,rmat:22:64,sc-msdoor,roadNet-CA,USA-road-d.CAL,USA-road-d.LKS},
  xticklabel style={font=\footnotesize, text=black, rotate=25, anchor=north east, inner sep=1pt},
  ytick={0.03125,0.0625,0.125,0.25,0.5,1,2,4,8},
  yticklabels={$1/32\times$,$1/16\times$,$1/8\times$,$1/4\times$,$1/2\times$,$1\times$,$2\times$,$4\times$,$8\times$},
  yticklabel style={font=\small, text=black},
  minor ytick={}, tick style={draw=none},
  ymajorgrids, major grid style={gridc, line width=0.5pt},
  axis x line*=bottom, axis y line*=left, x axis line style={inkmuted, -},
  y axis line style={draw=none},
  ylabel={Speedup (log scale)},
  ylabel style={text=black, font=\footnotesize},
  legend style={at={(0.5,-0.24)}, anchor=north, draw=none, fill=none,
    font=\small, column sep=6pt},
  legend columns=2,
  legend cell align=left,
  clip=false,
]
\addlegendimage{ink, dashed, line width=0.9pt}
\addlegendentry{GLAM (no optimization) ($1\times$)}
\addplot[ybar, bar width=0.1820, bar shift=0pt, area legend, draw=none, fill=cLagraph] coordinates {(-0.2333,1.1466) (0.7667,1.18468) (1.7667,2.22689) (2.7667,0.487689) (3.7667,1.58714) (4.7667,2.44205) (5.7667,3.25241)};
\addlegendentry{LAGraph}
\addplot[ybar, bar width=0.1820, bar shift=0pt, area legend, draw=none, fill=cNetworkx] coordinates {(3.0000,0.0560856) (4.0000,0.113996) (5.0000,0.156159) (6.0000,0.209667)};
\addlegendentry{NetworkX}
\addplot[ybar, bar width=0.1820, bar shift=0pt, area legend, draw=none, fill=cGlamPushPull] coordinates {(0.2333,1.37724) (1.2333,1.16911) (2.2333,1.23214) (3.2333,0.947086) (4.2333,1.00308) (5.2333,1.00559) (6.2333,1.01834)};
\addlegendentry{GLAM (push-pull)}
\draw[ink, dashed, line width=0.9pt] (axis cs:-0.5,1) -- (axis cs:6.5,1);
\node[anchor=south, font=\tiny] at (axis cs:-0.2333,1.21539) {$1.1\times$};
\node[anchor=south, font=\tiny] at (axis cs:0.7667,1.25576) {$1.2\times$};
\node[anchor=south, font=\tiny] at (axis cs:1.7667,2.36051) {$2.2\times$};
\node[anchor=north, font=\tiny] at (axis cs:2.7667,0.460084) {$0.49\times$};
\node[anchor=south, font=\tiny] at (axis cs:3.7667,1.68237) {$1.6\times$};
\node[anchor=south, font=\tiny] at (axis cs:4.7667,2.58857) {$2.4\times$};
\node[anchor=south, font=\tiny] at (axis cs:5.7667,3.44755) {$3.3\times$};
\node[anchor=south, font=\tiny, text=inkmuted] at (axis cs:0.0000,1.06) {n/a};
\node[anchor=south, font=\tiny, text=inkmuted] at (axis cs:1.0000,1.06) {n/a};
\node[anchor=south, font=\tiny, text=inkmuted] at (axis cs:2.0000,1.06) {n/a};
\node[anchor=north, font=\tiny] at (axis cs:3.0000,0.0529109) {$0.056\times$};
\node[anchor=north, font=\tiny] at (axis cs:4.0000,0.107543) {$0.11\times$};
\node[anchor=north, font=\tiny] at (axis cs:5.0000,0.147319) {$0.16\times$};
\node[anchor=north, font=\tiny] at (axis cs:6.0000,0.197799) {$0.21\times$};
\node[anchor=south, font=\tiny] at (axis cs:0.2333,1.45987) {$1.4\times$};
\node[anchor=south, font=\tiny] at (axis cs:1.2333,1.23926) {$1.2\times$};
\node[anchor=south, font=\tiny] at (axis cs:2.2333,1.30607) {$1.2\times$};
\node[anchor=north, font=\tiny] at (axis cs:3.2333,0.893478) {$0.95\times$};
\node[anchor=south, font=\tiny] at (axis cs:4.2333,1.06326) {$1\times$};
\node[anchor=south, font=\tiny] at (axis cs:5.2333,1.06593) {$1\times$};
\node[anchor=south, font=\tiny] at (axis cs:6.2333,1.07944) {$1\times$};
\end{axis}
\end{tikzpicture}
\caption{Betweenness centrality speedup  (higher is better).}
\label{fig:bc-speedup}
\end{figure}

Betweenness Centrality gives a way to determine the importance of a node or edge in a graph. It is decided based on the fraction of shortest paths that pass through a given node or edge. In this case, we consider Brandes betweenness centrality ~\cite{brandes-faster-2001}, and we evaluate an approximation of the score from a given number of source vertices. Figure \ref{fig:bc-speedup} compares the frameworks' performance in executing BC kernels. The evaluation performs one warmup and averages across three timed runs, with a timeout of 20 minutes per graph. The BC kernels are run with 10 source vertices. LAGraph outperforms the unoptimized version of the program by introducing push-pull optimization. GLAM identifies the same opportunity and inserts push-pull optimization to achieve similar performance gains for com-Orkut \cite{orkut} and soc-LiveJournal1 \cite{livejournal}. Similar to BFS, on the RMAT graph \cite{rmat} GLAM’s push-pull speedup does not match LAGraph's, since GLAM assumes a uniform non-fill distribution, which is untrue for the RMAT graph. On sc-msdoor \cite{msdoor}  and road networks \cite{roadnet-ca,usa-cal-lks}, push-pull optimizations yield no performance gain since kernels mostly push. However, the plot shows that unoptimized GLAM outperforms LAGraph on sc-msdoor, while LAGraph outperforms unoptimized GLAM on road networks. This discrepancy stems purely from differences in backend implementation between the two frameworks and is not due to the push-pull optimization. NetworkX fails to complete for com-Orkut \cite{orkut}, soc-LiveJournal1 \cite{livejournal}, and RMAT \cite{rmat}, and performs poorly on the others because betweenness centrality computation in NetworkX is not supported through the GraphBLAS backend and hence falls back to plain Python processing. 

\section{Related Works}

Related work falls into the following categories: DSLs that represent graph algorithms through linear algebra; prior work on the optimizations presented in this paper; other graph DSLs, libraries, and graph-processing systems.

GSTACO \cite{dima-gstaco-2023} is the closest related work; this DSL implements graph algorithms through a sequence of tensor expressions and loops. Other related work includes RECUMA \cite{sundram-compiling-2023}, a DSL for representing recurrence equations that can be used to specify graph algorithms. While these frameworks support representation of linear algebraic graph algorithms, they are restricted to generalized optimizations. GSTACO only supports common subexpression elimination and format swapping, whereas RECUMA supports loop fusion and auto-parallelization. Filtr \cite{vinaithirthan-filtr-2026} is a DSL that builds on top of RECUMA by adding support for algorithmic approximation, allowing users to prune the dynamic programming matrix through a pruning language. Unlike GLAM, these frameworks do not analyze the algebraic properties of operators within loops to transform programs into optimized variants mechanically.

Approaching push-pull from a loop-ordering perspective has been studied by both GSTACO \cite{dima-gstaco-2023} and GraphIt \cite{graphit}. Building on the idea of Halide \cite{ragan-kelley-decoupling-2012}, which was the first to separate the mechanism (the algorithm) from the policy (the schedule) \cite{senanayake-sparse-2020,ye-sparsetir-2023}, these frameworks support push-pull through schedules. GSTACO requires the schedule to explicitly specify loop ordering, while GraphIt requires specifying which statements are push-pull candidates and the direction of computation. After the programmer annotates push-pull candidates, GraphIt uses an autotuner to pick the best schedule. GLAM is the first compiler to use a cost-model-driven runtime heuristic to choose between push and pull without requiring the user to explicitly identify push-pull candidates, specify loop orders, or use an autotuner.

The active sets optimization presented in this paper relies on an input tensor mask to restrict computation to entries that changed. Sparsity Propagation \cite{ananias-multidirectional} presents a static analysis to propagate sparsity information through dataflow; however, it does not study sparsity propagation across loop boundaries and therefore cannot infer active sets. Magic Sets \cite{magic-sets,khamis-datalog-2022}, Wander Join \cite{li-wander-2016}, Diamond Hardened Joins \cite{birler-robust-2024} and Yannakaki's algorithm \cite{yannakakis-algorithms-1981,wang-yannakakis-2025,hu-treetracker-2026} are related database optimizations that attempt to order and/or mask table joins to avoid the computation of results that are unnecessary in the output. These ideas can be translated into the sparse tensor domain to identify the order in which sparse operands should be operated on to avoid computations that would be annihilated later. These optimizations, while sharing a resemblance with active sets, are only capable of identifying optimization opportunities in straight-line code, whereas active sets identify masking opportunities for statements executed within a loop.

The generalization of $\Delta$-stepping is the first of its kind. The use of stratified fixed points (Theorem \ref{thm:decompose-stratified}) within GLAM closely resembles stratification from Temporel \cite{temporel}. However, GLAM and Temporel perform stratification in different ways. Temporel is a compiler for datalog \cite{datalog} that uses stratification to convert non-monotone queries within recursion into temporally stratified statements, GLAM on the other hand converts a larger fixed point of einsum statements into smaller fixed points ordered such that later fixed points only depend on the former. Efficient evaluation of stratified statements resembles evaluation of incremental graph algorithms \cite{fan-incrementalizing-2021} and seminaïve evaluation \cite{naive-eval,semi-naive-eval} of Datalog.

Green Marl ~\cite{10.1145/2150976.2151013} is a DSL that allows users to represent graph algorithms with parallelization primitives and automatically identifies ways to apply fork-join parallelism. It applies common compiler optimizations which further improve performance. However, Green-Marl does not apply any graph-specific transformations. Ligra ~\cite{ligra} is a framework for representing traversal algorithms using vertexMap, EdgeMap, and vertexsubset primitives. Using these primitives, it's possible to obtain direction-oriented implementations of various algorithms. While it supports push-pull this way, it's not possible to represent other optimizations as compiler transforms in Ligra. GraphIt \cite{graphit} attempts to bridge the trade-off between cache locality, work efficiency, and parallelism while separating the algorithm from the schedule. GraphIt also supports push-pull, but like Ligra, it does not support generalized graph optimizations. GraphMAT ~\cite{graphmat} gives a way to translate vertex-centric programs into linear algebra, bridging the gap between vertex-centric graph programming and sparse array programming specifically for graphs. CombBLAS \cite{buluc-combinatorial-2011} and GraphBLAS ~\cite{kepner2016mathematical} provide linear algebra primitives for representing graph algorithms. LAGraph ~\cite{lagraph2019} implements graph algorithms with several optimizations ~\cite{push-pull-graphblas,delta-step-lagraph}; however, these are implemented by hand. Sparse Tensor Compiler, like TACO ~\cite{autoschedule-taco}, COMET \cite{tian-high-performance-2021} and Finch ~\cite{finch}, can also be used to represent graph algorithms directly. The challenge, however, is that these systems are built to lower tensor algebra expressions into specialized kernels based on each tensor's specified storage format. GLAM differs from general sparse tensor compilers because it operates on a higher-level IR that targets loop-level optimizations on blocks of tensor algebra expressions; this gives GLAM access to more information for loop-level optimizations, such as the three optimizations presented in this paper. 

Beyond the DSLs and libraries discussed in this related work, Graph Processing Frameworks \cite{diaz-perez-graph-2019} have been studied extensively in existing literature. These include frameworks such as Pregel\cite{malewicz-pregel-2010}, GBase \cite{kang-gbase-2011}, Terrace \cite{pandey-terrace-2021}, GraphX \cite{graphx}, Surfer \cite{surfer}, Totem \cite{totem}, Pegasus \cite{pegasus}. These frameworks are systems that provide users with an API to specify graph queries while abstracting away the computation model \cite{dean-mapreduce-2008,bsp,gas-model,diac-model}. The API for specifying computation either uses a vertex-centric \cite{malewicz-pregel-2010,graph-chi,graphlab}, edge-centric \cite{x-stream,chaos} or graph-centric \cite{surfer,graphx,totem} approach. GLAM can be used as a frontend for these systems, allowing users to represent graph algorithms concisely. GLAM removes the burden of writing optimized code from the user by mechanically transforming programs into optimized variants; GLAM can then lower the optimized programs to inputs that can be used by these systems for production-grade graph analytics.

\section{Conclusion}
The GLAM language is concise and performant, enabling users to develop graph analytics kernels easily. GLAM is, to the best of our knowledge, the first graph-based DSL to support generalized graph-algorithm optimizations via compiler rewrites. The three novel optimizations (active set, push-pull and $\Delta$-stepping) attest to the language's versatility and motivate the need to generalize optimizations beyond the scope of the original algorithms in which they were discovered.

\section*{Acknowledgements}
This work was supported by NSF POSE Award 2612044.



\bibliographystyle{ACM-Reference-Format}
\bibliography{references}

\onecolumn
\appendix
\section{Additional Graph Algorithms in GLAM}\label{app:graph-algos}

\definecolor{glamKW}{RGB}{0,70,160}      
\definecolor{glamName}{RGB}{140,20,90}   
\definecolor{glamAcc}{RGB}{115,70,165}   
\definecolor{glamTy}{RGB}{0,0,0}    
\definecolor{glamText}{gray}{0.12}       
\definecolor{glamGuide}{gray}{0.75}      
\lstdefinelanguage{GLAM}{
  sensitive=true,
  alsoother={@},  
  morekeywords={function,while,end,return,if,else,fixpoint},
  morekeywords=[2]{Tensor,size,transpose,arange,outdegree},
  morekeywords=[3]{where,min,max,first,second,secondi,udiv,splitmix64,xorshift64,
    pow,sqrt,abs,exp,log},
  morekeywords=[4]{Scalar,Dense,SparseList,SparseByteMap,SparseHash,Element},
  emph={MSSP,MSBFS,StronglyConnectedComponents,Betweenness,ConnectedComponents,FloydWarshall,
    MaximalMatching,MaximalIndependentSet,KTruss,RichClubCoefficient},
  literate=
    {@}{{\glamguide}}2
}
\lstset{
  language=GLAM,
  basicstyle=\glamcodesize\ttfamily\color{glamText},
  keywordstyle=\color{glamKW}\bfseries,
  keywordstyle=[2]\color{glamAcc},
  keywordstyle=[3]\color{glamAcc},
  keywordstyle=[4]\color{glamTy},
  emphstyle=\color{glamName},
  columns=flexible,
  keepspaces=true,
  aboveskip=0pt,
  belowskip=0pt,
  breaklines=true,
  breakatwhitespace=true
}
\lstdefinestyle{glamfmt}{keywordstyle=[2]\color{glamTy}}
\newcommand{\glamgap}{\vspace{7.5pt}}
\tcbset{
  glamboxsolo/.style={
    colback=gray!4, colframe=glamGuide,
    boxrule=0.4pt, arc=2pt,
    boxsep=0pt, left=10pt, right=10pt, top=8pt, bottom=8pt
  },
  glambox/.style={glamboxsolo, equal height group=#1}
}
\vspace{1em}
\begin{center}
  \begin{minipage}[t]{0.44\textwidth}
\vspace{0pt}
\begin{tcolorbox}[glamboxsolo]
\begin{lstlisting}
function FloydWarshall(D)
@fixpoint(D)
@@D[i,j] min= D[i,k] + D[k,j]
@end
@return D
end
\end{lstlisting}
\glamgap
\begin{lstlisting}[style=glamfmt]
D:Tensor(Dense(Dense(Element(Inf))))
n: Scalar(0)  
t: Scalar(0)
\end{lstlisting}
\end{tcolorbox}

\vspace{0.75em}
\begin{tcolorbox}[glamboxsolo]
\begin{lstlisting}
function MSBFS(G, S)
@m = size(S,0)
@n = size(G,0)
@front = Tensor(m, n)
@level = Tensor(m, n)
@unvis = Tensor(m, n)
@front[k,j] = S[k,j]
@unvis[k,i] = true
@lvl[] = 1
@nonempty[] = true
@while(nonempty[])
@@level[k,i] = level[k,i] | (front[k,i] * lvl[])
@@unvis[k,i] = unvis[k,i] and not front[k,i]
@@front[k,j] or= front[k,i] and G[i,j] and unvis[k,j]
@@lvl[] = lvl[] + 1
@@nonempty[] or= front[k,i]
@end
@return level
end
\end{lstlisting}
\glamgap
\begin{lstlisting}[style=glamfmt]
lvl: Scalar(0)  
nonempty: Scalar(false)
m: Scalar(0)  
n: Scalar(0)
G:Tensor(Dense(SparseList(Element(false))))
S:Tensor(Dense(SparseList(Element(false))))
level:Tensor(Dense(Dense(Element(0))))
unvis:Tensor(Dense(Dense(Element(false))))
front:Tensor(Dense(SparseByteMap(Element(false)))) 
    | Tensor(Dense(Dense(Element(false))))
\end{lstlisting}
\end{tcolorbox}
   \end{minipage}\hspace{2em}%
  \begin{minipage}[t]{0.50\textwidth}
\vspace{0pt}
\begin{tcolorbox}[glamboxsolo]
\begin{lstlisting}
function Betweenness(G, S)
@m = size(S,0)
@n = size(G,0)
@front = Tensor(m, n)
@paths = Tensor(m, n)
@unvis = Tensor(m, n)
@bc = Tensor(m, n)
@W = Tensor(m, n)
@upd = Tensor(m, n)
@H = Tensor(n, m, n)
@cent = Tensor(n)
@front[k,j] = where(S[k,j], 1.0, 0.0)
@paths[k,i] = 0.0
@unvis[k,i] = true
@d[] = 0
@nonempty[] = true
@while(nonempty[])
@@d[] = d[] + 1
@@paths[k,i] = paths[k,i] + front[k,i]
@@H[d[]-1,k,i] = front[k,i] > 0.0
@@unvis[k,i] = unvis[k,i] and (front[k,i] == 0.0)
@@front[k,j] += front[k,i] * G[i,j] * unvis[k,j]
@@nonempty[] or= front[k,i] > 0.0
@end
@
@bc[k,i] = 1.0
@while(d[] > 2)
@@W[k,j] = where(H[d[]-1,k,j], bc[k,j] / paths[k,j], 0.0)
@@upd[k,i] += where(H[d[]-2,k,i], G[i,j] * W[k,j], 0.0)
@@bc[k,i] = bc[k,i] + upd[k,i] * paths[k,i]
@@d[] = d[] - 1
@end
@cent[i] += bc[k,i]
@cent[i] = cent[i] - m[]
@return cent
end
\end{lstlisting}
\glamgap
\begin{lstlisting}[style=glamfmt]
d: Scalar(0)  nonempty: Scalar(false)
m: Scalar(0)  n: Scalar(0)
cent:Tensor(Dense(Element(0.0)))
bc:Tensor(Dense(Dense(Element(0.0))))
paths:Tensor(Dense(Dense(Element(0.0))))
G:Tensor(Dense(SparseList(Element(false))))
S:Tensor(Dense(SparseList(Element(false))))
H:Tensor(SparseHash(Dense(SparseList(Element(false)))))
front:Tensor(Dense(SparseByteMap(Element(0.0))))
    | Tensor(Dense(Dense(Element(0.0))))
W:Tensor(Dense(SparseByteMap(Element(0.0))))
    | Tensor(Dense(Dense(Element(0.0))))
upd:Tensor(Dense(SparseByteMap(Element(0.0))))
    | Tensor(Dense(Dense(Element(0.0))))
unvis:Tensor(Dense(Dense(Element(false))))
    | Tensor(Dense(SparseByteMap(Element(false))))
\end{lstlisting}
\end{tcolorbox}
  \end{minipage}
\end{center}

\clearpage
\begin{center}
  \begin{minipage}[t]{0.48\textwidth}
\vspace{0pt}
\begin{tcolorbox}[glamboxsolo]
\begin{lstlisting}
function KTruss(G, k)
@n = size(G,0)
@S = Tensor(n, n)
@C = Tensor(n, n)
@S[i,j] = G[i,j]
@last[] += G[i,j]
@nvals[] = 0
@changed[] = true
@while(changed[])
@@S_T = transpose(S)
@@C[i,j] += (S[i,j] != 0) * (S[i,m] != 0)
@@@* (S_T[j,m] != 0)
@@S[i,j] = where(C[i,j] >= k[] - 2, C[i,j], 0)
@@nvals[] += S[i,j] != 0
@@changed[] = nvals[] != last[]
@@last[] = nvals[]
@end
@return S
end
\end{lstlisting}
\glamgap
\begin{lstlisting}[style=glamfmt]
G:Tensor(Dense(SparseList(Element(false))))
S:Tensor(Dense(SparseList(Element(0))))
S_T:Tensor(Dense(SparseList(Element(0))))
C:Tensor(Dense(SparseList(Element(0))))
k: Scalar(0)
n: Scalar(0)
last: Scalar(0)
nvals: Scalar(0)
changed: Scalar(false)
\end{lstlisting}
\end{tcolorbox}

\vspace{0.75em}
\begin{tcolorbox}[glamboxsolo]
\begin{lstlisting}
function ConnectedComponents(G)
@n = size(G,0)
@W = Tensor(n, n)
@L_new = Tensor(n)
@L = arange(n)
@W[i,j] = where(G[i,j], 0.0, Inf)
@fixpoint(L)
@@L_new[j] min= L[i] + W[i,j]
@@L[i] = min(L[i], L_new[i])
@end
@return L
end
\end{lstlisting}
\glamgap
\begin{lstlisting}[style=glamfmt]
G:Tensor(Dense(SparseList(Element(false))))
W:Tensor(Dense(SparseList(Element(Inf))))
L:Tensor(Dense(Element(Inf)))
L_new:Tensor(Dense(Element(Inf)))
n: Scalar(0)
\end{lstlisting}
\end{tcolorbox}
  \end{minipage}\hspace{1.5em}%
  \begin{minipage}[t]{0.43\textwidth}
\vspace{0pt}
\begin{tcolorbox}[glamboxsolo]
\begin{lstlisting}
function MaximalIndependentSet(G, seed)
@n = size(G,0)
@deg = Tensor(n)
@cand = Tensor(n)
@iset = Tensor(n)
@score = Tensor(n)
@nmax = Tensor(n)
@mem = Tensor(n)
@nbrs = Tensor(n)
@
@deg[i] += G[i,j]
@cand[i] = deg[i] > 0.0
@iset[i] = deg[i] == 0.0
@s = arange(n)
@s[i] = splitmix64(s[i] + seed[])
@ncand[] += cand[i]
@while(ncand[] > 0)
@@score[i] = where(candidates[i], udiv(s[i], degree[i]), -Inf)
@@nmax[i] max= second(G[i,j],score[j])
@@mem[i] = cand[i] and (score[i] > nmax[i])
@@iset[i] = iset[i] or mem[i]
@@nbrs[j] or= mem[i] and G[i,j]
@@cand[i] = cand[i] and (not mem[i]) and (not nbrs[i])
@@ncand[] += cand[i]
@@s[i] = xorshift64(s[i])
@end
@return iset
end
\end{lstlisting}
\glamgap
\begin{lstlisting}[style=glamfmt]
G:Tensor(Dense(SparseList(Element(false))))
seed:Tensor(Dense(Element(0)))
deg:Tensor(Dense(Element(0.0)))
cand:Tensor(Dense(Element(false)))
iset:Tensor(Dense(Element(false)))
s:Tensor(Dense(Element(0)))
score:Tensor(Dense(Element(-Inf)))
nmax:Tensor(Dense(Element(-Inf)))
mem:Tensor(SparseByteMap(Element(false)))
nbrs:Tensor(Dense(Element(false)))
ncand: Scalar(0)
n: Scalar(0)
\end{lstlisting}
\end{tcolorbox}
  \end{minipage}
\end{center}

\clearpage
\begin{center}
  \begin{minipage}[t]{0.50\textwidth}
\vspace{0pt}
\begin{tcolorbox}[glamboxsolo]
\begin{lstlisting}
function StronglyConnectedComponents(G)
@n = size(G,0)
@FW = Tensor(n, n)
@BW = Tensor(n, n)
@f = Tensor(n)
@b = Tensor(n)
@f_new = Tensor(n)
@b_new = Tensor(n)
@found = Tensor(n)
@keep = Tensor(n, n)
@G_T = transpose(G)
@ind = arange(n)
@labels = n[]
@FW[i,j] = G[i,j]
@BW[i,j] = G_T[i,j]
@
@nvals[] = 1
@while(nvals[] > 0)
@@f[i] = ind[i]
@@fixpoint(f)
@@@f_new[j] min= first(f[i], FW[i,j])
@@@f[i] = min(f[i], f_new[i])
@@end
@@
@@b[i] = where(f[i] == ind[i], f[i], Inf)
@@fixpoint(b)
@@@b_new[j] min= first(b[i], BW[i,j])
@@@b[i] = min(b[i], b_new[i])
@@end
@@
@@found[i] = f[i] == b[i]
@@keep[i,j] = (not found[i]) and (f[i] == f[j])
@@@and (b[i] == b[j])
@@FW[i,j] = where(keep[i,j], FW[i,j], false)
@@BW[i,j] = where(keep[i,j], BW[i,j], false)
@@labels[i] min= where(found[i], f[i], n[])
@@nvals[] += keep[i,j]
@end
@return labels
end
\end{lstlisting}
\glamgap
\begin{lstlisting}[style=glamfmt]
G:Tensor(Dense(SparseList(Element(false))))
G_T:Tensor(Dense(SparseList(Element(false))))
FW:Tensor(Dense(SparseList(Element(false))))
BW:Tensor(Dense(SparseList(Element(false))))
ind:Tensor(Dense(Element(0)))
labels:Tensor(Dense(Element(0)))
f:Tensor(Dense(Element(Inf)))
b:Tensor(Dense(Element(Inf)))
f_new:Tensor(Dense(Element(Inf)))
b_new:Tensor(Dense(Element(Inf)))
found:Tensor(Dense(Element(false)))
keep:Tensor(Dense(SparseList(Element(false))))
nvals: Scalar(0)  n: Scalar(0)
\end{lstlisting}
\end{tcolorbox}
   \end{minipage}\hspace{1.5em}%
  \begin{minipage}[t]{0.46\textwidth}
\vspace{0pt}
\begin{tcolorbox}[glamboxsolo]
\begin{lstlisting}
function RichClubCoefficient(G)
@n = size(G,0)
@deg = Tensor(n)
@deg[i] += G[i,j]
@maxdeg[] max= deg[i]
@rcc = Tensor(maxdeg)
@k[] = 0
@while(k[] < maxdeg[])
@@N[] += deg[i] > k[]
@@E[] += G[i, j] and (deg[i] > k[])
@@@and (deg[j] > k[])
@@rcc[k[]] = where(N[] > 1,
@@@E[] / (N[] * (N[] - 1.0)), 0.0)
@@k[] = k[] + 1
@end
@return rcc
end
\end{lstlisting}
\glamgap
\begin{lstlisting}[style=glamfmt]
G:Tensor(Dense(SparseList(Element(false))))
deg:Tensor(Dense(Element(0)))
rcc:Tensor(Dense(Element(0.0)))
maxdeg: Scalar(0)
n: Scalar(0)
N: Scalar(0)
E: Scalar(0)
k: Scalar(0)
\end{lstlisting}
\end{tcolorbox}
  \end{minipage}
\end{center}

\end{document}